\RequirePackage[T1]{fontenc}
\documentclass[10pt,journal,onecolumn,a4paper]{IEEEtran}
\usepackage[margin=1in]{geometry}

\usepackage{fontspec}
\usepackage{amsmath,amssymb,bm}
\usepackage{booktabs,tabularx,array,multirow,makecell}
\usepackage{graphicx}
\usepackage{xcolor}
\usepackage{tikz}
\usetikzlibrary{arrows.meta,positioning,fit,calc,shapes.geometric,decorations.pathreplacing}
\usepackage{listings}
\usepackage{algorithm,algpseudocode}
\usepackage{url}
\usepackage{xurl}
\usepackage{microtype}
\usepackage{booktabs}
\usepackage{multirow}

\usepackage{flafter}
\usepackage{placeins}
\usepackage{float}
\usepackage[hidelinks]{hyperref}
\usepackage{subcaption}

\usepackage[normalem]{ulem}
\newcommand{\delete}[1]{}

\newcommand{\arcqml}{\textsc{ArcQML}}

\definecolor{ArcBlue}{HTML}{7B95C6}
\definecolor{ArcLink}{HTML}{176B87}
\definecolor{ArcRed}{HTML}{C85E62}
\definecolor{ArcGreen}{HTML}{67A583}
\definecolor{ArcPurple}{HTML}{49C2D9}
\definecolor{ArcOrange}{HTML}{F59C7C}
\definecolor{ArcDark}{HTML}{253746}
\definecolor{ArcGray}{HTML}{66727D}
\definecolor{ArcRule}{HTML}{BAC5CD}
\definecolor{ArcPale}{HTML}{F2F6F8}

\hypersetup{
  pdftitle={ArcQML: A Rust-native Quantum Machine Learning Framework},
  pdfauthor={Songtao Liu, Xiangzhen Zhou, Fanxu Meng, Zhengyi Liu, Mingyu Huang, Xianglong Liu, Shenggang Ying},
  pdfsubject={ArcQML software paper},
  colorlinks=true,
  linkcolor=ArcLink,
  citecolor=ArcLink,
  urlcolor=ArcLink
}

\newfontfamily\bodycodefont{lmmono10-regular.otf}[Scale=1,
  BoldFont=lmmonolt10-bold.otf,
  ItalicFont=lmmono10-italic.otf,
  BoldItalicFont=lmmonolt10-boldoblique.otf
]
\newcommand{\code}[1]{{\bodycodefont #1}}


\title{\arcqml{}: A Rust-native Quantum Machine Learning Framework}

\author{%
\begin{tabular}{c}
Songtao Liu\textsuperscript{1},
Xiangzhen Zhou\textsuperscript{1,2,*},
Fanxu Meng\textsuperscript{2,*},
Zhengyi Liu\textsuperscript{1},
Mingyu Huang\textsuperscript{1},\\
Xianglong Liu\textsuperscript{1},
Shenggang Ying\textsuperscript{3},
Guolong Cui\textsuperscript{1},
Zihao Liu\textsuperscript{1},
and Jinlong Chen\textsuperscript{1}\\[0.45em]
\small\textsuperscript{1}Arclight Quantum Computing Inc.\\
\small\textsuperscript{2}Nanjing Tech University\\
\small\textsuperscript{3}Institute of Software, Chinese Academy of Sciences\\
\small\textsuperscript{*}Corresponding authors:
\href{mailto:zhouxiangz@qq.com}{zhouxiangz@qq.com},
\href{mailto:mengfanxuchina@163.com}{mengfanxuchina@163.com}
\end{tabular}
}
\begin{document}
\raggedbottom

\maketitle

\begin{abstract}

Variational Quantum Algorithms (VQAs) combine a quantum ansatz with classical optimization of a task-dependent loss function. To simplify their implementation, we present \arcqml{}, a quantum machine learning framework implemented natively in Rust. \arcqml{} provides core capabilities for quantum circuit construction, state vector simulation, observable expectation evaluation, automatic differentiation, and parameter optimization. \arcqml{} supports single-state and batched-state vector simulation and represents observables as real linear combinations of Pauli strings. During gradient-based optimization, expectation values are returned as differentiable tensors that can be directly composed with classical operations and loss functions. Reverse-mode automatic differentiation propagates the derivatives of loss function through the classical operations, while a customized adjoint backward rule computes the gradients of circuit parameters. \arcqml{} supports applications including Variational Quantum Eigensolver (VQE), Quantum Neural Network (QNN), quantum state analysis, unitary synthesis, etc. We benchmark \arcqml{} against four baseline quantum machine learning frameworks: MindQuantum, PennyLane, TensorCircuit, and TensorFlow Quantum. Across 27 shared VQE benchmark configurations covering six molecular systems with 4–14 qubits and 6–134 circuit layers, \arcqml{} achieves average speedups of up to 4.17× and uses as little as approximately 1/90 of the peak resident memory required by the selected baseline quantum frameworks. For ten-qubit QNN across 25 configurations with 1–40 circuit layers and 4–64 CPU workers, \arcqml{} achieves average training speedups of up to 51.89×. These results demonstrate \arcqml{}’s high computational efficiency across the evaluated workloads. The source code is available at \url{https://quantumquill.arclightquantum.com/en/modules/arcqml/index.html}.

\end{abstract}

 \clearpage \setcounter{tocdepth}{1} \tableofcontents \clearpage

\section{Introduction and Framework Overview}

Quantum computing provides a new computational model based on quantum superposition, interference, and entanglement, and offers advantages for some specific problems in chemistry, optimization, simulation, and machine learning \cite{cao2019quantum, georgescu2014quantum, biamonte2017quantum}. However, currently available quantum computers remain constrained by limited qubit counts, gate errors, and restricted circuit depth. In today's Noisy Intermediate-Scale Quantum (NISQ) stage, Variational Quantum Algorithms (VQAs) \cite{cerezo2021variational}, such as Variational Quantum Eigensolver (VQE) \cite{peruzzo2014variational} and Quantum Approximate Optimization Algorithm (QAOA) \cite{farhi2014quantum}, have become an important practical approach. Such VQAs use parameterized quantum circuits (PQCs) to prepare trial states, and then evaluate a task-dependent loss function using expectation values of selected observables. A classical optimizer updates the trainable parameters with the aim of minimizing this loss function.

A practical framework for gradient-based simulation of VQAs needs to support parameterized circuit construction, observable representation, state vector simulation, expectation value evaluation, gradient computation, and parameter optimization. For quantum machine learning tasks, initial quantum states, circuit parameters, and observable expectation values should be flexibly composable with classical tensor operations and loss functions. In addition, many tasks require a shared PQC to be evaluated on multiple input states, making batched-state simulation an important consideration.

To address these challenges, we present \arcqml{}, a Rust-native quantum machine learning framework for constructing PQCs, simulating their execution, and optimizing their parameters. \arcqml{} provides a native Rust API and an optional Python API extension for common workflows. It integrates circuit construction, parameter management, Pauli-sum observables, state vector simulation, automatic differentiation, loss functions, and classical optimizers into a unified workflow. This design provides a common differentiable programming environment while allowing users to control the quantum state and circuit execution explicitly.

\begin{figure}[]
    \centering
    \includegraphics[width=\textwidth]{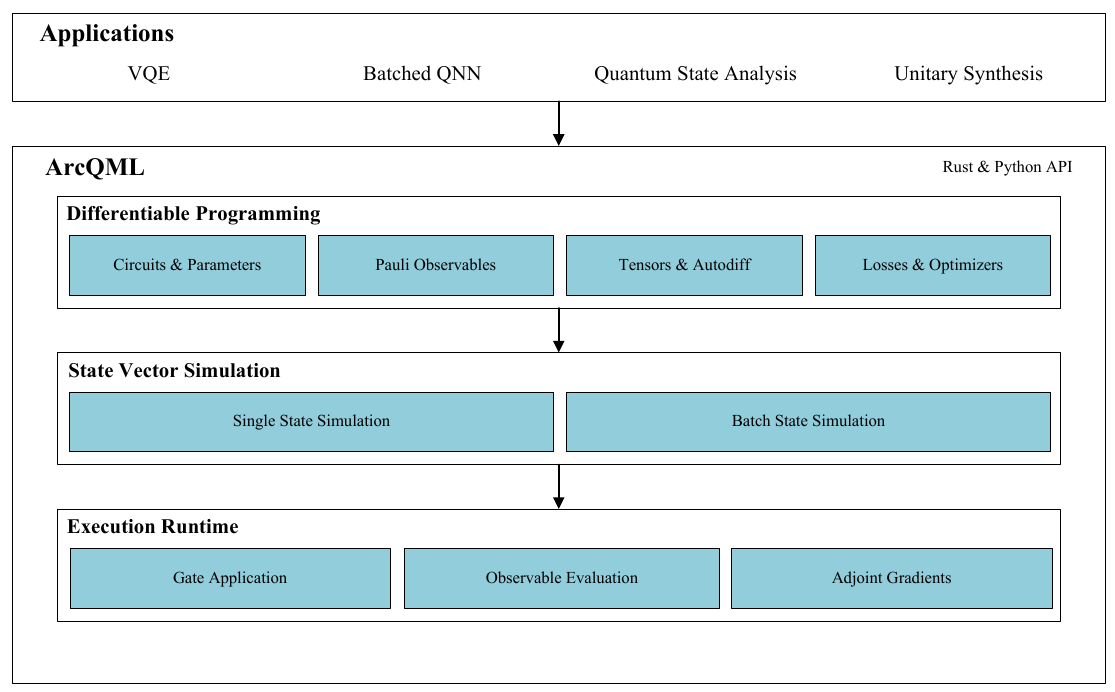}
    \caption{Layered architecture of \arcqml{}.}
    \label{fig:architecture}
\end{figure}

A central design of \arcqml{} is that, in addition to circuit parameters, both initial quantum states and quantum expectation values can participate in the classical differentiable computation graph. An initial state may be constructed from the output of an upstream classical neural network, while the expectation values produced by quantum circuit execution can serve as differentiable inputs to subsequent classical network layers and loss functions. This enables quantum and classical components to be composed into a unified end-to-end model. During reverse-mode automatic differentiation, gradients are propagated through the entire hybrid computation graph, while a customized adjoint method is used to efficiently compute gradients of circuit parameters. Consequently, users can jointly train classical networks and PQCs without manually managing a separate quantum-gradient procedure.

As shown in Figure~\ref{fig:architecture}, \arcqml{} is organized as a layered framework. At the user-facing layer, the Rust framework manages quantum circuits, trainable parameters, observables, tensor operations, automatic differentiation, loss functions, and classical optimizers. The simulation layer provides single-state and batched-state vector simulation. A batch represents multiple independent initial quantum states that share the same circuit and observable, which is particularly useful for some Quantum Neural Network (QNN) tasks. At the lower execution layer, a native runtime performs bound-circuit execution, gate application, derivative evaluation, and adjoint numerical computation. This layered design allows users to focus on algorithm construction and programming without directly handling the low-layer details of numerical state evolution and circuit execution.

The current implementation provides CPU-based dense pure-state simulation with double-precision complex amplitudes. It supports parameterized and fixed quantum gates, parameter sharing, custom unitary gates, Pauli strings and real Pauli-sum observables, exact expectation values, terminal sampling for a single state, and state-analysis utilities including probabilities, marginal probabilities, fidelity, and Bloch vectors. In addition to variational training, \arcqml{} provides utilities for parameter checkpointing, circuit visualization, and unitary synthesis.

The contributions of this work are summarized as follows: 

\begin{itemize}

    \item We introduce a Rust-native quantum machine learning framework that unifies PQCs and classical differentiable programming through a shared tensor-based automatic differentiation method; 
    
    \item We provide single-state and batched-state vector simulation, together with adjoint differentiation to compute gradients of circuit parameters; 
    
    \item We provide high-level workflows for representative quantum machine learning tasks, including VQE and QNN;
    
    \item As reported in Section~VII, benchmarks on selected VQE and QNN workloads show that \arcqml{} runs substantially faster and uses less peak memory than the baseline frameworks evaluated.
    
\end{itemize}

The remainder of this paper is organized as follows. Section~II reviews the related works. Section~III introduces the core elements of \arcqml{}, including tensors, trainable parameters, quantum circuits, and Pauli observables. Section~IV describes forward state vector simulation and execution, covering quantum state representation, circuit execution, observable expectation evaluation, and CPU parallelism. Section~V presents reverse-mode differentiation and variational optimization, including gradient propagation through the computation graph, adjoint gradient computation for circuit parameters and initial states, and trainable parameter updates. Section~VI demonstrates representative workflows for VQE and QNN. Section~VII reports the experimental evaluation and reproducibility settings. Section~VIII discusses the current limitations and future directions of \arcqml{}, and Section~IX concludes the paper.

\section{Related Works}

Several frameworks have been developed to support quantum programming, circuit simulation, and hybrid quantum–classical optimization. These frameworks provide different characteristics of circuit abstractions, execution backends, differentiation methods, and integration with classical machine learning libraries. Representative examples include Qiskit, Cirq, PennyLane, TensorFlow Quantum, TensorCircuit, and MindQuantum.

Qiskit \cite{javadiabhari2024quantumcomputingqiskit} is a widely used quantum software development kit that provides tools for circuit construction, transformation, compilation, and execution. Its extensible architecture supports workflows spanning classical simulation and quantum hardware. Within this ecosystem, Qiskit Machine Learning \cite{sahin2025qiskitmachinelearningopensource} provides quantum kernels, quantum neural networks, and learning algorithms for classification and regression. Its integration with PyTorch through the TorchConnector allows quantum models to participate in classical automatic-differentiation workflows. Qiskit therefore provides both general-purpose quantum programming infrastructure and application-level support for quantum machine learning. Cirq similarly provides abstractions for constructing, manipulating, and executing quantum circuits, with particular attention to hardware characteristics and NISQ devices. Its support for parameterized circuits, noise models, and simulation makes it a useful foundation for quantum algorithm development and higher-level learning frameworks.

PennyLane \cite{bergholm2022pennylaneautomaticdifferentiationhybrid} focuses directly on differentiable quantum programming. It represents quantum computations through quantum nodes that can be composed with classical numerical operations and machine learning models. Its interfaces to libraries such as PyTorch and JAX allow gradients to propagate through hybrid quantum–classical computations, while its device architecture supports multiple simulators and quantum hardware providers. Depending on the selected device and execution configuration, PennyLane supports differentiation approaches including parameter-shift rules, simulator backpropagation, and adjoint differentiation. These capabilities make it closely related to the differentiable programming model considered in this work.

TensorFlow Quantum \cite{broughton2021tensorflowquantumsoftwareframework} integrates quantum circuit execution into the TensorFlow ecosystem. It combines Cirq-based circuit representations with quantum simulation and differentiable operations that can be incorporated into TensorFlow and Keras models. This design supports hybrid learning workflows in which PQCs interact with classical neural-network components and optimization routines. Its principal contribution is to make quantum models accessible through the abstractions and training infrastructure of an established machine learning framework.

TensorCircuit \cite{Zhang_2023} adopts a tensor-network-based approach to quantum circuit simulation and interfaces with numerical backends such as TensorFlow and JAX. Through these backends, it supports automatic differentiation, just-in-time compilation, vectorized execution, and hardware acceleration. Its design is particularly relevant to gradient-based variational quantum algorithms, which require repeated circuit evaluation and gradient computation.

MindQuantum \cite{xu2024mindsporequantumuserfriendlyhighperformance} combines quantum circuit simulation and gradient evaluation with integration into the MindSpore machine learning ecosystem. It provides parameterized circuits, Hamiltonian representations, and interfaces for constructing and training hybrid quantum–classical models. Its emphasis on efficient variational computation makes it a particularly relevant comparison for both VQE and QNN. Together with PennyLane, TensorFlow Quantum, and TensorCircuit, it forms the set of baseline frameworks evaluated in this work.

\section{Core Elements of \arcqml{}}

\arcqml{} organizes a variational quantum program around four closely connected parts: \code{Tensor}, trainable parameters, quantum circuits, and Pauli observables. These parts define the user-facing representation of a hybrid quantum-classical workflow. A circuit specifies how a quantum state evolves, an observable specifies the quantity to be evaluated, and tensors and parameters connect the resulting expectation value to classical differentiation and optimization. This chapter introduces the data contracts and programming semantics of these four parts. 

\begin{figure}[]
    \centering
    \includegraphics[width=\textwidth]{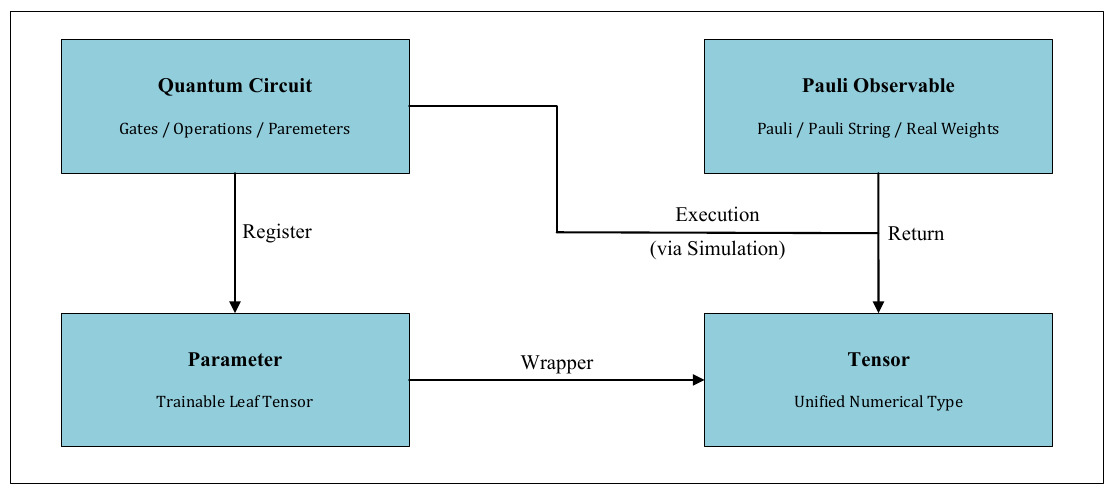}
    \caption{Relationships among the core elements of \arcqml{}.}
    \label{fig:core_elements_relationship}
\end{figure}

Figure~\ref{fig:core_elements_relationship} summarizes the relationships among the core elements of \arcqml{}. A Parameter wraps a leaf Tensor and is registered in a quantum circuit. Together with a Pauli string as observable, the circuit is executed by the simulator to produce a differentiable expectation tensor.

\subsection{\code{Tensor} Representation and Dynamic Automatic Differentiation}

\code{Tensor} is the fundamental numerical object in \arcqml{}. It represents data itself together with its shape, data type, storage layout, and automatic-differentiation metadata. The current implementation stores tensor data as dense arrays and supports real, complex, integer, and boolean tensor types. In VQAs, double-precision real tensors are typically used for circuit parameters, expectation values, and loss functions, whereas double-precision complex tensors are typically used for quantum state amplitudes.

A \code{Tensor} may act either as a leaf variable or as the output of a differentiable operation. Leaf tensors can be marked as requiring gradients, while tensors produced by differentiable operations retain links to their parent tensors through a dynamic computation graph. During reverse-mode differentiation, \arcqml{} traverses this graph from a scalar loss \code{Tensor} and accumulates the corresponding gradients to its trainable parameters.

This design enables quantum and classical computations to be expressed in a common numerical representation. For example, a quantum expectation value can be combined with a target value through a Mean Squared Error (MSE) loss, passed through classical element-wise operations, or aggregated with other model outputs. The resulting loss remains a scalar \code{Tensor} whose backward evaluation propagates gradients through both the classical operations and the quantum circuit evaluation.

\arcqml{} also provides common differentiable numerical operations, including element-wise arithmetic, broadcasting, matrix multiplication, reductions, normalization, and nonlinear functions. These operations allow users to construct classical preprocessing, loss functions, and postprocessing without leaving the \code{Tensor} computation graph. Gradient recording can be disabled for validation and inference, so that forward evaluation does not retain unnecessary reverse-mode context in these situations.

\subsection{Trainable \code{Parameter} and Circuit Parameterization}

A \code{Parameter} wraps a \code{Tensor} and records its trainability status. \code{Parameter} provides the bridge between classical optimization process and PQCs. In the current framework, quantum gate parameters are scalar real values, typically represented by single- or double-precision float tensors. Each \code{Parameter} can carry a name, gradient state, and trainability status.

\arcqml{} distinguishes between fixed gate values and trainable gate parameters. A fixed gate stores a numerical value that remains unchanged during optimization. A parameterized gate can either create a new trainable parameter or reference an existing parameter registered in the circuit. Referencing an existing parameter is important for constructing ansatzes with shared variables. If the same parameter is used by multiple gates, the corresponding gradient contributions are accumulated during reverse evaluation, but the optimizer updates the shared parameter only once.

A circuit stores its parameters in a parameter table, while parameterized operations retain references to parameters in that table rather than copying their numerical values. Consequently, an optimizer can update the parameter values after each training step without rebuilding the circuit. At the next execution, the circuit can automatically bind the updated values to the corresponding gate operations.

\subsection{Qubits, Gates, and Circuit Representation}

A quantum circuit in \arcqml{} is defined by its number of qubits, an ordered sequence of operations, and a table of trainable parameters. Each operation consists of a gate and the qubits on which that gate acts. The order of operations specifies the order of state evolution, so a circuit with operations $(G_1, G_2, \ldots, G_m)$ represents the unitary transformation: 

\begin{equation}
    U = G_m G_{m-1} \cdots G_1.
\end{equation}

\arcqml{} provides fixed gates, parameterized gates, controlled gates, and custom unitary gates. All of these gates can be used for state preparation and circuit construction. Trainable gate parameters define the circuit's variational degrees of freedom. The gate set includes entangling operations such as CNOT, which can create entanglement between qubits for suitable input states and is essential for representing correlations between qubits. Custom unitary gates allow users to introduce validated unitary matrices when the built-in gate set is insufficient for a specific circuit structure.

\arcqml{} follows a fixed qubit-index convention. Qubit $q_0$ corresponds to the Least Significant Bit (LSB) of the computational-basis index. For an $n$-qubit basis state,

\begin{equation}
\lvert b_{n-1} \cdots b_1 b_0 \rangle,
\end{equation}

the associated state vector index is: 

\begin{equation}
\sum_{k=0}^{n-1} b_k 2^k.
\end{equation}

This convention is used consistently by circuit execution, state vector storage, observable evaluation, and sampling output. For multi-qubit operations, the qubit order supplied when constructing an operation determines the local basis ordering of the corresponding gate matrix. Making these conventions explicit is necessary for reproducibility, especially when importing quantum states or comparing results with other frameworks.

\arcqml{} also supports circuit validation, cloning, and composition. Validation checks the consistency of qubit indices, parameter references, and gate definitions. Circuit composition makes it possible to assemble larger circuits from reusable subcircuits. When two circuits are combined, their independent parameters can be remapped or explicitly bound to shared parameters, allowing users to choose whether the two circuit components remain independent or are optimized jointly.

\subsection{Pauli Observables and Hamiltonian Representation}

\arcqml{} uses Pauli operators and their linear combinations to represent observables. A Pauli string acting on an $n$-qubit system is written as: 

\begin{equation}
P = \bigotimes_{q=0}^{n-1} P_q, \qquad P_q \in \{I, X, Y, Z\}.
\end{equation}

A Hamiltonian or general observable is represented as a real weighted sum of Pauli strings: 

\begin{equation}
H = \sum_{j=1}^{M} c_j P_j, \qquad c_j \in \mathbb{R}.
\end{equation}

This representation is suitable for many VQAs. In VQE tasks, for example, a molecular Hamiltonian is mapped to a weighted sum of Pauli terms. In QNN tasks, the expectation value of a selected Pauli operator or Pauli sum provides a scalar readout that can be used to form a prediction.

\code{SparsePauliOp} stores the number of qubits and a collection of Pauli terms with finite real coefficients. Equivalent names such as \code{Hamiltonian} and \code{PauliSum} may be used in different application contexts, but they share the same underlying representation. During state vector evaluation, \arcqml{} prepares an execution-oriented form of the observable. Diagonal terms can be evaluated efficiently from basis-state amplitudes, while non-diagonal Pauli strings are represented through their action on basis indices and complex phases. This prepared representation can be reused when the same observable is evaluated repeatedly during training.

For a quantum state $\lvert \psi \rangle$ and a Hamiltonian observable $H$, the expectation value returned by \arcqml{} is defined as: 

\begin{equation}
\mathcal{E} = \langle \psi \rvert H \lvert \psi \rangle.
\end{equation}

For a single state, the result is a scalar \code{Tensor}. For a batch of independent states, the result is a one-dimensional \code{Tensor} shaped $[B]$ containing one expectation value for each state. This output convention makes the observable evaluation suitable for both scalar objectives, such as VQE energy minimization, and sample-wise objectives, such as batched classification loss objectives.

\section{Forward State Vector Simulation and Execution}

\arcqml{} currently implements an ideal pure-state simulator based on dense state vectors. The backend supports both a single quantum state and a batch of independent quantum states. These two execution forms share the same gate semantics, qubit-index convention, circuit representation, and observable model, but differ in their storage layout, output shape, and parallel execution strategy. On this backend, the stateful interface supports explicit state evolution, analysis, and terminal sampling, whereas the functional interface evaluates circuit-observable expectations without modifying the stored state and returns differentiable \code{Tensor} results for variational training.

\subsection{Pure-State Representation and Storage Conventions}

An $n$-qubit pure state is represented by a complex vector: 

\begin{equation}
\lvert \psi \rangle = \sum_{x=0}^{2^n-1} \alpha_x \lvert x \rangle, \qquad \alpha_x \in \mathbb{C},
\end{equation}

subject to the normalization condition: 

\begin{equation}
\sum_{x=0}^{2^n-1} \lvert \alpha_x \rvert^2 = 1.
\end{equation}

\arcqml{} stores the amplitudes as a contiguous dense \code{Tensor} of double-precision complex values. For a single state, the \code{Tensor} has shape $[2^n]$.

The amplitude at position $x$ corresponds to the computational basis state whose binary representation is $x$. \arcqml{} follows a little-endian qubit-index convention: $q_0$ is the LSB of the basis-state index. Thus, for $\lvert b_{n-1} \cdots b_1 b_0 \rangle$, the corresponding state vector index is: 

\begin{equation}
x = \sum_{k=0}^{n-1} b_k 2^k.
\end{equation}

For example, in a two-qubit system, applying an $X$ gate to $q_0$ transforms $\lvert 0 0 \rangle$ into $\lvert 0 1 \rangle$, whereas applying it to $q_1$ transforms $\lvert 0 0 \rangle$ into $\lvert 1 0 \rangle$.

A simulator created without a user-provided initial state is initialized to: 

\begin{equation}
\lvert 0 \rangle^{\otimes n},
\end{equation}

for which the first amplitude is one and all remaining amplitudes are zero. A user-provided state must be stored as a contiguous CPU-dense complex \code{Tensor}, have exactly $2^n$ amplitudes, and satisfy the normalization condition. The current implementation accepts a numerical normalization error of at most $10^{-10}$.

The storage requirement of a single dense state vector grows exponentially with the number of qubits:

\begin{equation}
M_{\mathrm{state}} = O(2^n).
\end{equation}

Because every amplitude is stored as a double-precision complex value, the base amplitude buffer requires approximately: 

\begin{equation}
16 \times 2^n\ \mathrm{bytes},
\end{equation}

excluding \code{Tensor} metadata and additional buffers required by circuit execution or differentiation. This exponential scaling is an inherent property of dense state vector simulation.

\subsection{Quantum Gate Application and Runtime Execution}

For a circuit consisting of $m$ operations, \arcqml{} evolves the initial state in circuit order:

\begin{equation}
\lvert \psi_k \rangle = G_k \lvert \psi_{k-1} \rangle, \qquad k = 1, \ldots, m,
\end{equation}

where $\lvert \psi_0 \rangle$ denotes the initial state. The final state is therefore: 

\begin{equation}
\lvert \psi_m \rangle = G_m G_{m-1} \cdots G_1 \lvert \psi_0 \rangle.
\end{equation}

A gate acting on $k$ selected qubits is applied directly to the relevant groups of amplitudes. \arcqml{} does not construct a full $2^n \times 2^n$ matrix for every gate. Instead, the executor determines the global basis indices associated with each local $k$-qubit basis and updates the corresponding amplitudes using $2^k \times 2^k$ local matrix of the gate.

The order of the qubits supplied to a gate determines its local basis convention. The first qubit in the operation corresponds to the LSB of the local matrix index. For controlled gates, the public circuit interface places the control qubits before the target qubit. These conventions are validated before execution and are used consistently by fixed, parameterized, controlled, and custom unitary gates.

\begin{figure}[htbp]
    \centering
    \setlength{\fboxrule}{1pt}
    \setlength{\fboxsep}{10pt}
    \fbox{
        \begin{minipage}{\dimexpr\textwidth-2\fboxsep-2\fboxrule\relax}
            \centering
            \includegraphics[width=\linewidth]{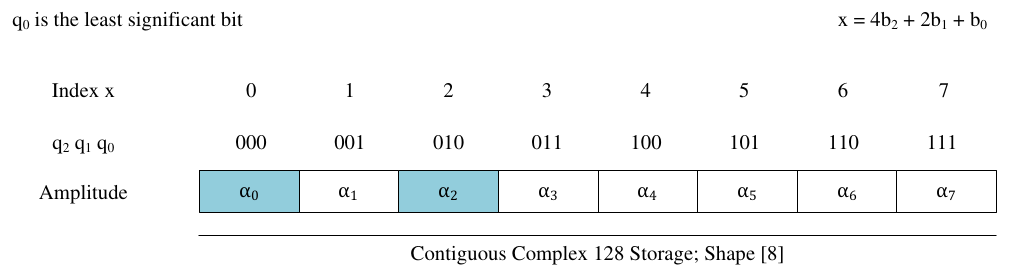}
            \par\vspace{0.5em}
            \subcaption{State Vector Storage and Basis Indexing}
            \label{fig:state_diagram_a}
            \par\vspace{1em}
            \hrule
            \vspace{1em}
            \includegraphics[width=\linewidth]{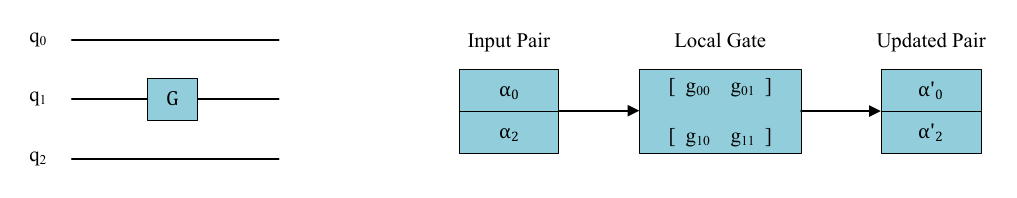}
            \par\vspace{0.5em}
            \subcaption{Local Gate Application on $q_1$}
            \label{fig:state_diagram_b}
        \end{minipage}
    }
    \caption{State vector storage and local gate application in \arcqml{}. (a) Three-qubit basis states are indexed as $x = 4b_2 + 2b_1 + b_0$, with amplitudes stored contiguously. (b) A gate on $q_1$ applies the same $2 \times 2$ matrix to the pairs $(0, 2)$, $(1, 3)$, $(4, 6)$, and $(5, 7)$. The highlighted pair is updated as $(\alpha'_0, \alpha'_2)^{\mathsf T} = G(\alpha_0, \alpha_2)^{\mathsf T}$.}
    \label{fig:state_diagram}
\end{figure}

Figure~\ref{fig:state_diagram} illustrates the state vector layout and local gate application using a three-qubit example. With $q_0$ as the LSB, a gate on $q_1$ updates amplitude pairs whose indices differ by $2$, without constructing the full $8 \times 8$ operator.

Frequently used gates are implemented through dedicated numerical paths. Other supported gates and custom unitary operations can use a general local-matrix application procedure. For a fixed small gate arity, the computational cost remains proportional to the state vector dimension. A generic $k$-qubit dense gate requires $O(2^{n + k})$ arithmetic operations in the current local-matrix procedure, which reduces to $O(2^n)$ when $k$ is treated as a small constant.

Before a parameterized gate is executed, its parameter references are resolved against the circuit parameter table. The current scalar values of parameters are inserted into the gate representation, while the association between each gate parameter and its original \code{Tensor} is retained for differentiation. Consequently, the updated parameters take effect in the next circuit execution without requiring the circuit topology to be reconstructed.

\subsection{Single-State Simulator}

\code{StateVectorSimulator} stores one state vector and provides both stateful and functional execution semantics. Stateful gate application replaces the simulator's current state with the evolved state. Applying several gates or circuits consecutively therefore continues the evolution from the state produced by the preceding operation.

Starting from the stored state $\lvert \psi \rangle$, applying circuits $U_1$ and then $U_2$ through the stateful interface produces: 

\begin{equation}
\lvert \psi' \rangle = U_2 U_1 \lvert \psi \rangle.
\end{equation}

The current amplitudes can subsequently be used for state analysis, expectation-value evaluation, or terminal sampling. Resetting the simulator discards the current state and its associated computation graph and restores the state to $\lvert 0 \rangle^{\otimes n}$.

The functional execution path has different semantics. Given a circuit $U(\boldsymbol{\theta})$ and an observable $H$, it computes: 

\begin{equation}
f(\boldsymbol{\theta}) = \operatorname{Re} \left[ \langle \psi_0 \rvert 
U^\dagger(\boldsymbol{\theta}) H U(\boldsymbol{\theta}) \lvert \psi_0 \rangle \right]
\end{equation}

from the simulator's current state $\lvert \psi_0 \rangle$, but does not modify the simulator's stored state. The returned result is a real scalar \code{Tensor}. Repeated functional evaluations therefore begin from the same stored simulator state unless the user explicitly modifies or resets it. The two execution modes serve different purposes and should not be treated as interchangeable.

\begin{table*}[!htbp]
\centering
\caption{Comparison of the stateful and functional execution modes in \arcqml{}.}
\label{tab:execution_modes}
\small
\begin{tabular}{
p{0.18\textwidth}
p{0.37\textwidth}
p{0.37\textwidth}}
\hline
\textbf{Property} &
\textbf{Stateful execution} &
\textbf{Functional whole-circuit execution} \\
\hline
State effect &
Updates the simulator's current state &
Does not modify the simulator's current state \\
Execution granularity &
One gate or operation at a time &
One complete circuit evaluation \\
Main output &
Evolved amplitudes or state-derived quantities &
Observable expectation \code{Tensor} \\
Autograd representation &
Individual gate and expectation nodes &
One whole-circuit expectation node \\
Typical use &
State preparation, amplitude inspection, state analysis, and sampling &
Variational training and loss evaluation \\
Reverse method &
Gate-wise local backward rules &
Adjoint whole-circuit backward rule \\
\hline
\end{tabular}
\end{table*}

When gradient recording is active and either the initial state or a circuit parameter requires differentiation, the complete circuit expectation is represented as one automatic-differentiation node. The forward pass preserves the final state, the observable-transformed final state, and the execution plan required for reverse evaluation. When gradient recording is disabled, the backend performs only the forward evaluation and does not retain these reverse-mode contexts.

\subsection{Batch-State Simulator}

\code{BatchStateVectorSimulator} represents $B$ independent $n$-qubit pure states using a \code{Tensor} of shape $[B, 2^n]$. Its layout can be written as: 

\begin{equation}
\Psi = 
\begin{bmatrix}
\alpha_{0, 0} & \alpha_{0, 1} & \cdots & \alpha_{0, 2^n-1}\\
\alpha_{1, 0} & \alpha_{1, 1} & \cdots & \alpha_{1, 2^n-1}\\
\vdots & \vdots & \ddots & \vdots\\
\alpha_{B-1, 0} & \alpha_{B-1, 1} & \cdots & \alpha_{B-1, 2^n-1}
\end{bmatrix}.
\end{equation}

Each row is validated as an independent normalized quantum state:

\begin{equation}
\sum_{x=0}^{2^n-1} \lvert \alpha_{b, x} \rvert^2 = 1, \qquad b=0, \ldots, B-1.
\end{equation}

A batch represents multiple independent initial states that share the same circuit topology, circuit parameters, and observable. \arcqml{} therefore applies the same circuit $U(\boldsymbol{\theta})$ to every row:

\begin{equation}
\lvert \psi_b' \rangle = U(\boldsymbol{\theta}) \lvert \psi_b \rangle.
\end{equation}

The corresponding observable evaluation produces one value per row: 

\begin{equation}
y_b = \operatorname{Re} \left[ \langle \psi_b' \rvert H \lvert \psi_b' \rangle\right],
\end{equation}

and the complete result is a real \code{Tensor} of shape $[B]$.

\begin{figure}[!htbp]
    \centering
    \setlength{\fboxrule}{1pt}
    \setlength{\fboxsep}{10pt}
    \fbox{
        \begin{minipage}{\dimexpr\textwidth-2\fboxsep-2\fboxrule\relax}
            \centering
            \includegraphics[width=\linewidth]{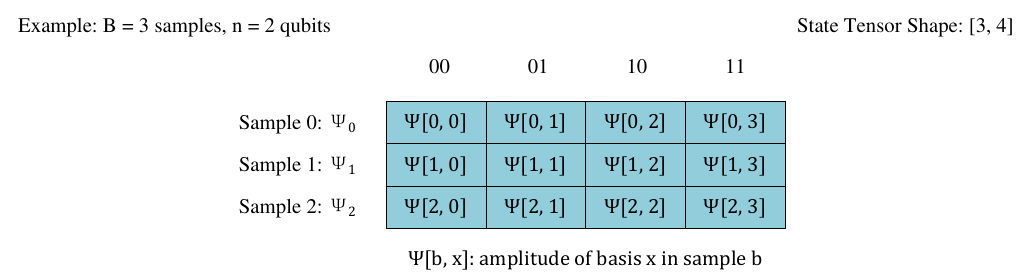}
            \par\vspace{0.5em}
            \subcaption{Batch Storage}
            \label{fig:batch_diagram_a}
            \par\vspace{1em}
            \hrule
            \vspace{1em}
            \includegraphics[width=\linewidth]{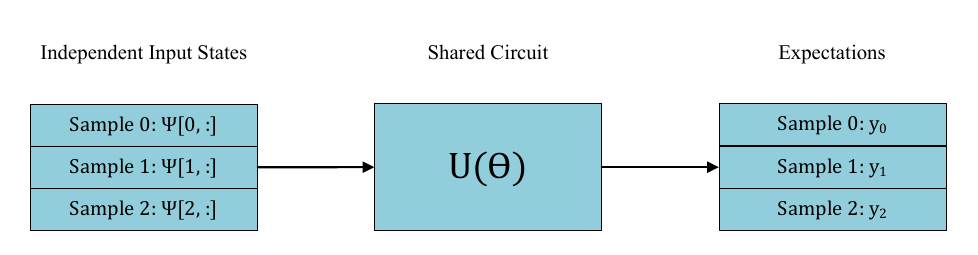}
            \par\vspace{0.5em}
            \subcaption{Shared Circuit Batch Evaluation}
            \label{fig:batch_diagram_b}
        \end{minipage}
    }
    \caption{Batched state vector simulation in \arcqml. (a) Three two-qubit states form a \code{Tensor} of shape $[3, 4]$, where $\Psi[b, x]$ denotes the amplitude of basis state $x$ in sample $b$. (b) All samples share the circuit $U(\boldsymbol{\theta})$ and observable $H$, producing one expectation value per sample and an output \code{Tensor} of shape $[B]$.}
    \label{fig:batch_diagram}
\end{figure}

Figure~\ref{fig:batch_diagram} illustrates the batch layout and shared-circuit evaluation in \arcqml{}. Each row stores an independent quantum state, while a common circuit and observable produce one expectation value per sample.

This representation is suitable for QNN tasks, where different data samples are encoded as different initial quantum states while sharing a common PQC.

\subsection{Pauli Expectation Evaluation}

For a Pauli-sum observable: 

\begin{equation}
H = \sum_{j=1}^{M} c_j P_j,
\end{equation}

\arcqml{} first prepares an execution-oriented representation. Terms containing only $I$ and $Z$ are diagonal in the computational basis and are merged into a real diagonal vector. Their contribution is evaluated directly from the basis-state probabilities:

\begin{equation}
\langle H_{\mathrm{diag}} \rangle = \sum_x d_x \lvert \alpha_x \rvert^2,
\end{equation}

where $d_x$ is the accumulated diagonal coefficient for basis index $x$.

Terms containing $X$ or $Y$ are non-diagonal because they map one computational basis state to another. \arcqml{} represents each such term using a bit-flip mask, a phase mask, its real coefficient, and the number of $Y$ operators modulo four. For a basis index $x$, the corresponding source or destination index is obtained through: 

\begin{equation}
x' = x \oplus m_{\mathrm{flip}},
\end{equation}

while the phase is determined from the Pauli-$Y$ factors and the parity of the masked bits. This representation allows the backend to calculate both the expectation value and $H \lvert \psi \rangle$ without constructing a dense $2^n \times 2^n$ Hamiltonian matrix.

The compiled observable representation is created lazily and stored with the observable. Repeated evaluations of an unchanged observable reuse this representation. Modifying the observable invalidates the cached representation, ensuring that subsequent evaluations remain consistent with its public mathematical definition.

For differentiable execution, the backend can calculate $H \lvert \psi \rangle$ and $\operatorname{Re} \langle \psi \rvert H \lvert \psi \rangle$ in the same operation. The transformed state is then available to initialize the adjoint state during reverse evaluation, avoiding a second application of the same observable between the forward and backward stages.

\subsection{CPU Parallelism and Execution Strategy}

CPU parallelism is enabled by default through \arcqml{}'s parallel feature. \arcqml{} places parallel work at the outermost independent dimension available to the calling path. For a batch with shape $[B,2^n]$, different rows represent independent quantum states and can therefore be scheduled as separate Rayon tasks. In the current implementation, each thread processes one batch row. It executes the complete circuit, evaluates the observable, and performs the complete adjoint scan for that row when required.

Operations within one row remain serial at this orchestration level. In particular, the batch training path uses serial row-local observable and derivative kernels after parallelism has already been introduced across batch rows. This policy prevents nested Rayon regions from repeatedly scheduling fine-grained work inside an existing parallel task. It also keeps the forward-state, Hamiltonian-state, adjoint-state, and derivative-state buffers local to the task that owns the corresponding batch row.

Single-state simulation uses the same whole-circuit representation but has no batch dimension over which to distribute independent row tasks. When the parallel feature is enabled, the differentiable single-state observable path can parallelize the construction of $H \lvert \psi \rangle$ over state vector amplitudes.

\subsection{Terminal Sampling}

Terminal sampling is currently provided only for the single-state simulator. For a normalized state: 

\begin{equation}
\lvert \psi \rangle = \sum_x \alpha_x \lvert x \rangle,
\end{equation}

the probability of observing basis state $x$ is: 

\begin{equation}
p(x) = \lvert \alpha_x \rvert^2.
\end{equation}

The simulator constructs this probability distribution from its current stored state and independently draws the requested number of samples. A user-supplied random seed produces reproducible counts for the same state, whereas omitting the seed uses a newly generated random seed.

Measurement results are formatted in the display order of $q_{n-1} \cdots q_1 q_0$. A circuit must first be applied through the stateful interface if the user wishes to sample from its output state. 

\subsection{Validations}

Before execution, \arcqml{} validates the state representation, circuit, gates, and observable. The principal checks include:

\begin{itemize}
    \item a nonzero number of qubits and a representable state vector dimension;
    \item CPU-dense, contiguous, double-precision complex state storage;
    \item an exact state shape of $[2^n]$ or $[B, 2^n]$;
    \item normalization of the single state or every batch row;
    \item consistent qubit counts among the simulator, circuit, and observable;
    \item valid and nonrepeated qubit indices for each gate;
    \item agreement between gate arity and the number of supplied qubits;
    \item valid scalar floating-point values for bound circuit parameters.
\end{itemize}

These checks establish consistent execution semantics before the numerical Runtime is invoked and prevent malformed states or circuit operations from reaching low-layer gate kernels.

\section{Reverse-Mode Differentiation and Variational Optimization}

This section focuses on the reverse evaluation of operations: how a classical objective supplies upstream gradients to the quantum expectation node, how the adjoint-state method computes circuit-parameter and initial-state gradients, and how the same differentiation rule extends to batches.

\subsection{Dynamic Reverse-Mode Automatic Differentiation}

At each differentiable operation recorded in the \code{Tensor} graph, \arcqml{} stores its parent tensors and a local backward rule. Let an operation produce an output tensor $y = F(x_1, \ldots, x_r)$. During reverse-mode differentiation, the operation receives an upstream gradient $\bar{y}$ and computes a vector-Jacobian product for each input:

\begin{equation}
\bar{x}_i = \left( \frac{\partial y}{\partial x_i} \right)^{\mathrm{T}} \bar{y}, \qquad i=1, \ldots, r.
\end{equation}

This formulation avoids explicitly constructing a full Jacobian matrix. Starting from the final objective, the automatic-differentiation engine traverses the graph in reverse topological order and accumulates contributions arriving at the same tensor. This accumulation is required when a parameter is used by multiple operations or when a tensor belongs to multiple branches of the computation graph.

Calling backward propagation on a scalar loss implicitly sets an upstream gradient of one. A non-scalar output requires either a subsequent reduction to a scalar loss or an explicit upstream gradient with the same shape, data type, device, and layout as the output. By default, gradients are retained on leaf tensors, including trainable circuit parameters, while intermediate tensors retain their gradients only when explicitly requested.

The computation graph is released after backward propagation unless graph retention is enabled. \arcqml{} also records the version of every parent tensor required by a backward operation. If one of these tensors is modified in place between forward and backward execution, the version mismatch is reported instead of silently computing a gradient from inconsistent forward data.

For complex tensors, \arcqml{} adopts the conjugate Wirtinger vector-Jacobian-product convention for real-valued objectives. This convention is used when gradients are propagated to complex initial-state tensors through a differentiable quantum expectation.

\subsection{Quantum Expectation as a Differentiable \code{Tensor} Operation}

The functional execution path exposes a complete circuit-observable evaluation as a single differentiable \code{Tensor} operation. From the perspective of the outer computation graph, the internal quantum gates are not represented as separate graph nodes. Instead, the operation connects the expectation output directly to the initial-state tensor and the registered circuit-parameter tensors.

When gradient recording is enabled and at least one of these parent tensors requires differentiation, \arcqml{} records one quantum expectation node. Its forward context retains the final state, the observable-transformed final state $H \lvert \psi_m \rangle$, and the internal circuit representation required by the reverse scan. Although the quantum evolution is represented by one atomic node, its output remains an ordinary \code{Tensor}. Subsequent arithmetic operations, reductions, and loss functions therefore create ordinary classical nodes after the quantum operation. If the resulting scalar objective is written as: 

\begin{equation}
\mathcal{L} = \ell(E, y),
\end{equation}

the automatic-differentiation engine supplies the quantum node with the upstream derivative: 

\begin{equation}
g = \frac{\partial\mathcal{L}}{\partial E}.
\end{equation}

This upstream value contains the complete derivative contribution of every classical operation between the expectation value and the final objective. If gradient recording is disabled, or if none of the parent tensors requires a gradient, the simulator performs the same numerical expectation evaluation without creating an automatic-differentiation node or retaining the terminal states required by the adjoint pass.

\subsection{Adjoint Differentiation}

The quantum expectation node uses an adjoint backward rule to evaluate circuit parameter gradients. Unlike finite-difference or parameter-shift rule, the method does not require separate full-circuit evaluations at shifted parameter values. Because the circuit is represented as one operation in the outer \code{Tensor} graph, its local backward rule performs a single reverse scan over the internal circuit representation.

For the derivation, define the forward state after the $k$th operation as: 

\begin{equation}
\lvert \psi_k \rangle = U_k \lvert \psi_{k-1} \rangle, \qquad k=1, \ldots, m.
\end{equation}

For an observable $H$, the terminal adjoint state is initialized as: 

\begin{equation}
\lvert \lambda_m \rangle = H \lvert \psi_m \rangle.
\end{equation}

The adjoint state is propagated backwards through the circuit according to: 

\begin{equation}
\lvert \lambda_{k-1} \rangle = U_k^{\dagger} \lvert \lambda_k \rangle.
\end{equation}

Suppose the $s$th parameter slot of operation $U_k$ is controlled by the scalar parameter $\phi_{k,s}$. The derivative state associated with this slot is: 

\begin{equation}
\lvert d_{k,s} \rangle = \frac{\partial U_k}{\partial\phi_{k, s}} \lvert \psi_{k-1} \rangle.
\end{equation}

If $g=\partial \mathcal{L} / \partial E$ is the upstream derivative supplied by the classical part of the graph, the contribution of this gate parameter to the final loss is: 

\begin{equation}
\frac{\partial\mathcal{L}}{\partial\phi_{k,s}} = 2g\ \mathrm{Re} \left[ \langle \lambda_k \rvert d_{k,s} \rangle \right].
\end{equation}

The reverse procedure begins with the saved terminal state $\lvert \psi_m \rangle$. At operation $U_k$, \arcqml{} first applies $U_k^{\dagger}$ to the forward-state buffer, reconstructing $\lvert \psi_{k-1} \rangle$. The analytic derivative of the relevant gate parameter slot is then applied to this reconstructed state. Its overlap with the current adjoint state produces the local parameter-gradient contribution. Finally, the adjoint state is propagated through $U_k^{\dagger}$ before the algorithm proceeds to the preceding operation.

\begin{figure}[!htbp]
    \centering
    \setlength{\fboxrule}{1pt}
    \setlength{\fboxsep}{10pt}
    \fbox{
        \begin{minipage}{\dimexpr\textwidth-2\fboxsep-2\fboxrule\relax}
            \centering
            \includegraphics[width=\linewidth]{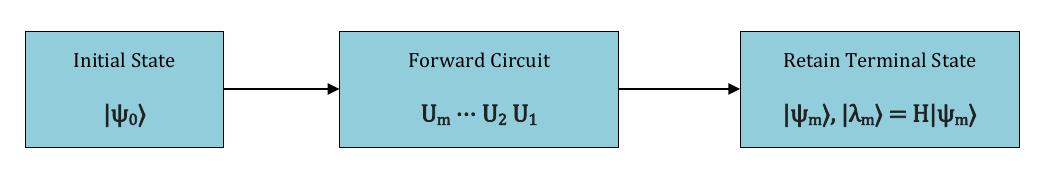}
            \par\vspace{0.5em}
            \subcaption{Forward Evaluation and Retained States}
            \label{fig:adjoint_diagram_a}
            \par\vspace{1em}
            \hrule
            \vspace{1em}
            \includegraphics[width=\linewidth]{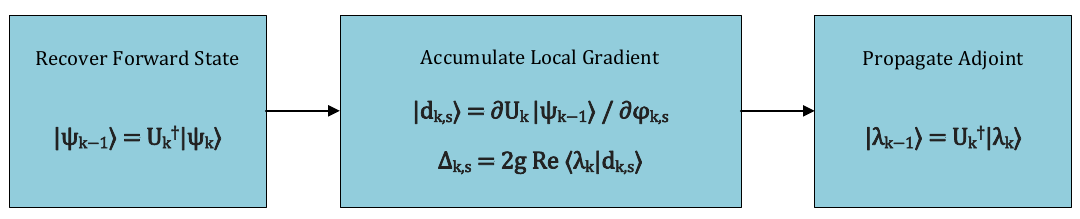}
            \par\vspace{0.5em}
            \subcaption{Backward Reverse Scan}
            \label{fig:adjoint_diagram_b}
        \end{minipage}
    }
    \caption{Adjoint differentiation in \arcqml{}. (a) Forward execution retains the terminal state $\lvert \psi_m \rangle$ and the adjoint seed $\lvert \lambda_m \rangle = H \lvert \psi_m \rangle$. (b) Gates are traversed in reverse order to reconstruct forward states, accumulate parameter-gradient contributions, and propagate adjoint states. Here $g = \partial L / \partial E$ is the upstream gradient, and $s$ indexes a gate's parameter slots. Contributions to shared circuit parameters are summed.}
    \label{fig:adjoint_diagram}
\end{figure}

Figure~\ref{fig:adjoint_diagram} summarizes the adjoint backward rule. Each reverse step reconstructs the preceding forward state, accumulates local parameter-gradient contributions, and propagates the adjoint state to the preceding gate.

A circuit parameter may be referenced by more than one gate or by multiple parameter slots. Let $b(k,s)$ denote the circuit parameter associated with slot $s$ of operation $k$. The gradient of a shared circuit parameter $\theta_p$ is the sum of all corresponding local contributions: 

\begin{equation}
\frac{\partial\mathcal{L}}{\partial\theta_p} = \sum_{\{(k,s)\,:\,b(k,s)=p\}} 2g\ \mathrm{Re} \left[ \left \langle \lambda_k \left \rvert \frac{\partial U_k}{\partial\phi_{k, s}} \right \lvert \psi_{k-1} \right \rangle \right].
\end{equation}

Therefore, parameter sharing does not create duplicate optimizer variables. Gradient contributions from all occurrences are accumulated in the same parameter tensor, which is updated once per optimizer step.

The adjoint procedure also supports differentiation with respect to a complex initial state. Under the complex-gradient convention used by \arcqml{}, the initial-state gradient is: 

\begin{equation}
\nabla_{\psi_0} \mathcal{L} = 2g \lvert \lambda_0 \rangle.
\end{equation}

Equivalently, for an arbitrary state perturbation $\lvert \delta \psi_0 \rangle$, the corresponding directional derivative is: 

\begin{equation}
\delta \mathcal{L} = \mathrm{Re} \left[ \left \langle \nabla_{\psi_0} \mathcal{L} \middle \rvert \delta \psi_0 \right \rangle \right].
\end{equation}

This capability allows a quantum expectation to propagate gradients not only to circuit parameters but also to differentiable state-preparation results produced earlier in a computation graph.

Only the terminal state $\lvert \psi_m \rangle$, the transformed terminal state $H \lvert \psi_m \rangle$, and the circuit execution representation are retained for the circuit-level backward rule. Intermediate state vectors are reconstructed by applying inverse gates during the reverse scan instead of being stored for every circuit operation. Consequently, the state-buffer memory required by the adjoint computation is proportional to the state vector dimension and does not grow linearly with circuit depth.

\subsection{Batched Vector-Jacobian Products}

For the batched expectation vector, a subsequent classical objective supplies one upstream derivative for each output element:

\begin{equation}
g_b = \frac{\partial\mathcal{L}}{\partial E_b}, \qquad b=1, \ldots, B.
\end{equation}

The batched backward operation therefore evaluates a vector-Jacobian product rather than explicitly constructing the complete Jacobian matrix of all expectation values with respect to all circuit parameters. For a shared circuit parameter $\theta_p$, \arcqml{} accumulates contributions over both batch rows and gate occurrences:

\begin{equation}
\frac{\partial\mathcal{L}}{\partial\theta_p} = \sum_{b=1}^{B} \sum_{\{(k, s): b(k, s) = p\}} 2g_b\ \mathrm{Re} \left[ \left \langle \lambda_k^{(b)} \left \rvert \frac{\partial U_k}{\partial \phi_{k, s}} \right \lvert \psi_{k-1}^{(b)} \right \rangle \right].
\end{equation}

The inner sum accounts for multiple gate slots that reference the same circuit parameter, while the outer sum combines the contributions produced by different input states. If the initial batched-state tensor requires a gradient, its $b$th row receives

\begin{equation}
\nabla_{\psi_0^{(b)}}\mathcal{L} = 2 g_b \lvert \lambda_0^{(b)} \rangle.
\end{equation}

The upstream vector is normally generated automatically by a differentiable batch loss. For example, when the loss is the mean of the individual sample losses, the factor $1/B$ enters each $g_b$ through the classical reduction and is therefore already included in the adjoint parameter gradient.

\subsection{Differentiable Objectives and Parameter Updates}

\arcqml{} provides differentiable loss functions, including but not limited to MSE Loss, $L_1$ Loss, and cross-entropy Loss. Application-specific objectives may also be constructed by composing existing \code{Tensor} operations. When an objective cannot be expressed using the available operators, a custom differentiable operation can be defined. Users need to provide the forward context and local vector-Jacobian product rule for the custom operation.

After reverse evaluation, the accumulated gradients can be consumed by the provided optimizers. Parameters marked as non-trainable are skipped during the optimizer update, while parameters without an accumulated gradient remain unchanged. Because leaf gradients accumulate across backward calls, a conventional training iteration explicitly clears the parameter gradients after each optimizer step.

\section{Representative Application Workflows}

This section demonstrates how components are combined in two representative end-to-end applications: VQE for molecular ground-state energy estimation and QNN for binary classification. The VQE example uses single-state simulation to minimize the expectation value of the Hamiltonian. The QNN example uses batch-state simulation to train a quantum neural network for binary classification. Together, they illustrate the two principal simulation patterns supported by the current framework: direct optimization of a quantum expectation value and optimization of a classical loss function constructed from a batch of quantum expectation values. The descriptions in this section follow the Rust implementation of \arcqml{}. Corresponding Python examples expose the same common workflow through the optional Python extension.

\subsection{VQE for Molecular $H_2$}

\subsubsection{Problem Definition and Hamiltonian}

A molecule can occupy many states with different energies, and the state with the lowest energy is called the ground state. Molecular ground-state energies are fundamental to predicting molecular stability, chemical reactivity, and material properties. As the system size increases, direct classical calculations based on the full many-body representation require exponentially increasing memory and computation time. VQE uses a quantum device to prepare parameterized quantum states and estimate their energy expectation values, while a classical computer updates the variational circuit parameters. Through this hybrid quantum–classical approach, VQE avoids the substantial classical overhead of storing and diagonalizing the full Hamiltonian matrix.

Let $E_0$ denote the smallest eigenvalue of the system Hamiltonian $H$. For any normalized quantum state $\lvert \psi \rangle$, the variational principle gives: 

\begin{equation}
\langle \psi \rvert H \lvert \psi \rangle \geq E_0.
\end{equation}

A PQC $U(\boldsymbol{\theta})$ can therefore be constructed. Starting from an easily prepared reference state $\lvert \phi_0 \rangle$, the circuit evolves it into a parameterized quantum state: 

\begin{equation}
\lvert \psi (\boldsymbol{\theta}) \rangle = U (\boldsymbol{\theta}) \lvert \phi_0 \rangle.
\end{equation}

In quantum chemistry, the electronic Hamiltonian is typically first expressed in a second-quantized form \cite{szabo2012modern} involving fermionic creation and annihilation operators. After selecting the active electrons and active orbitals, a fermion-to-qubit mapping, such as the Jordan-Wigner transformation \cite{jordan1928paulische}, is applied to convert it into a qubit Hamiltonian that can be processed by a quantum computer:

\begin{equation}
H = \sum_j c_j P_j,
\end{equation}

where $c_j$ is a real-valued coefficient and $P_j$ is a Pauli string composed of the Pauli $X$, $Y$, and $Z$ operators and the identity operator.

The resulting objective function is the energy expectation value of the Hamiltonian with respect to the parameterized quantum state: 

\begin{equation}
E(\boldsymbol{\theta}) = \langle \psi (\boldsymbol{\theta}) \rvert H \lvert \psi (\boldsymbol{\theta}) \rangle = \sum_j c_j \langle \psi (\boldsymbol{\theta}) \rvert P_j \lvert \psi (\boldsymbol{\theta}) \rangle.
\end{equation}

A classical optimizer iteratively updates the circuit parameters to minimize $E(\boldsymbol{\theta})$. The minimum energy obtained in this manner is a variational upper bound on the ground-state energy $E_0$. When the parameterized circuit is sufficiently expressive to cover the ground state and the optimization converges adequately, the resulting energy can approach the exact ground-state energy.

\arcqml{} example considers an $H_2$ molecule with an interatomic distance of $0.70$~\AA{} in the STO-3G basis. The active space contains two electrons and two spatial orbitals. After a Jordan-Wigner transformation, the electronic problem is represented by four qubits and a Hamiltonian containing 15 real-weighted Pauli strings.

The coefficients and Pauli strings are generated in advance by an electronic-structure workflow and stored in a JSON file. At program initialization, they are loaded into a \code{SparsePauliOp}, so the same observable can be reused throughout the optimization. For this configuration, the Hartree-Fock energy is $-1.1173490350562805$ Hartree, while the reference ground-state energy is $-1.1361894542078266$ Hartree.

\subsubsection{Reference State and Variational Circuit}

The simulator begins in a state of $\lvert 0000 \rangle$. Under the qubit convention, the Hartree-Fock occupation is prepared by applying Pauli-$X$ gates to qubits $q_0$ and $q_1$. The resulting state is displayed as $\lvert 0011 \rangle$ in the order $q_3q_2q_1q_0$.

\begin{figure}[!htbp]
    \centering
    \includegraphics[width=0.7\textwidth]{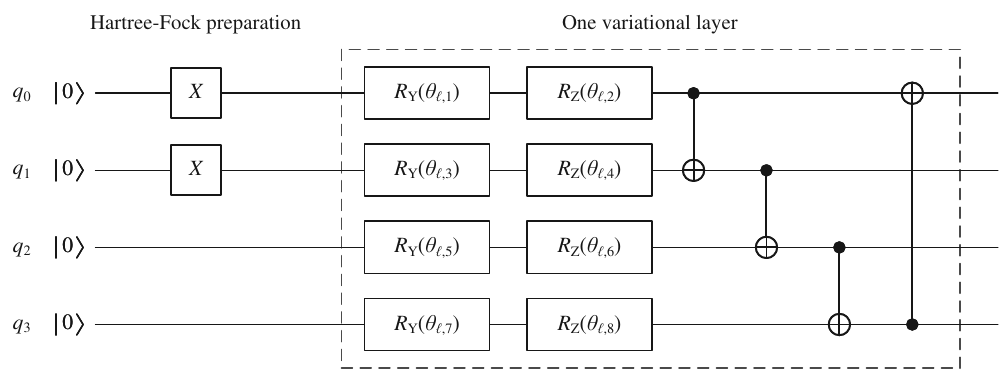}
    \caption{Four-qubit VQE circuit for molecular $H_2$. The $X$ gates on $q_0$ and $q_1$ prepare the Hartree-Fock reference state. The dashed block represents one hardware-efficient layer comprising $R_Y$ and $R_Z$ rotations on each qubit followed by a ring of CNOT gates. The layer is repeated six times with independent parameters.}
    \label{fig:vqe_h2_circuit}
\end{figure}

As shown in Figure~\ref{fig:vqe_h2_circuit}, the reference-state preparation is followed by a six-layer hardware-efficient ansatz. Within each layer, an $R_Y$ rotation and an $R_Z$ rotation are applied to every qubit. A ring of CNOT gates then couples each qubit to its successor, including the connection from the final qubit back to the first. Each layer contains eight trainable rotation angles, giving a total of 48 circuit parameters.

To avoid initializing every gate with an identical value, the $k$th parameter is initialized according to: 

\begin{equation}
\theta_k = 0.04 \sin(0.37k), \qquad k=1, \ldots, 48.
\end{equation}

This deterministic initialization produces small positive and negative rotation angles and makes the example reproducible.

\subsubsection{Differentiable Energy Minimization}

Let $U(\boldsymbol{\theta})$ denote the complete circuit, including reference-state preparation and the trainable ansatz. \arcqml{} evaluates: 

\begin{equation}
E(\boldsymbol{\theta}) = \operatorname{Re} \left[ \langle 0000 \rvert U^{\dagger} (\boldsymbol{\theta}) H_{H_2} U(\boldsymbol{\theta}) \lvert 0000 \rangle \right]
\end{equation}

through the functional single-state simulation interface. The returned energy is a scalar \code{Tensor} and therefore serves directly as the optimization objective. Calling backward propagation on this \code{Tensor} invokes the adjoint rule and accumulates gradients in the 48 registered circuit parameters.

The released example performs 100 optimization steps using Adam \cite{kingma2014adam} with a learning rate of $0.05$. Each step consists of an energy evaluation, backward propagation, a parameter update, and gradient clearing. Because functional execution does not modify the simulator's stored initial state, the same simulator, circuit, and Hamiltonian objects are reused across all optimization steps. Updated parameter values are resolved when the next energy evaluation begins.

The example compares the optimized energy with the reference ground-state energy and checks whether the absolute error satisfies the conventional chemical-accuracy threshold: 

\begin{equation}
\left \lvert E (\boldsymbol{\theta}^{*}) - E_0 \right \rvert < 1.6 \times 10^{-3}\ \mathrm{Hartree}.
\end{equation}

This workflow covers single-state simulation, Pauli-sum expectation evaluation, scalar reverse-mode differentiation, and direct optimization of circuit parameters.

\subsection{QNN for Classification}

\subsubsection{Problem Definition}

Binary classification is a supervised learning task in which a model learns to assign each sample to one of two mutually exclusive classes based on its input features. Here, we use the German Credit dataset to classify applicants as creditworthy or non-creditworthy. The dataset's \texttt{Creditability} label provides the class labels: 0 denotes non-creditworthy applicants (30\% of the records), and 1 denotes creditworthy applicants (70\%).

In this example, a QNN is constructed as a parameterized binary classifier. Each record is first preprocessed and encoded into a quantum state, after which all samples are processed by the same PQC. The Pauli-Z expectation value of qubit 5 is evaluated at the circuit output and used as a binary classification logit. During training, the ground-truth labels provide supervision, and the circuit parameters are updated by minimizing the binary cross-entropy loss, encouraging the model predictions to agree more closely with the true labels.

\subsubsection{Data Preparation}

The second workflow constructs a variational quantum classifier using the German Credit dataset. The dataset contains 1000 records and a binary Creditability field. The original value $1$ denotes a creditworthy applicant and $0$ denotes a non-creditworthy applicant. The example treats the latter as the positive class and therefore defines the training label as: 

\begin{equation}
y_i = 1 - Creditability_i.
\end{equation}

Ten input columns are selected, covering account balance, previous credit status, credit purpose, savings, employment duration, guarantor information, available assets, concurrent credit, housing type, and the number of credits at the bank. Each selected feature is associated with one of ten qubits.

For each feature column, the current example applies min-max scaling to map the original values into the angular interval $[\pi/2, 3\pi/2]$:

\begin{equation}
x'_{i,q} = \frac{\pi}{2} + \frac{x_{i, q}-x_q^{\min}}{x_q^{\max}-x_q^{\min}} \pi,
\end{equation}

where $x_{i,q}$ is feature $q$ of sample $i$. A deterministic shuffle with random seed $4$ is then used to divide the 1000 records into 800 training samples, 100 validation samples, and 100 test samples.

\subsubsection{Product-State Encoding and Batched Input}

For each sample, feature $x'_{i, q}$ is encoded on qubit $q$ by applying $R_X(x'_{i, q})$ followed by $R_Z(x'_{i, q})$ to $\lvert 0 \rangle$. The corresponding single-qubit state is: 

\begin{equation}
\lvert \phi(x'_{i, q}) \rangle = R_Z (x'_{i, q}) R_X (x'_{i, q}) \lvert 0 \rangle = e^{-i x'_{i, q}/2} \cos \left (\frac{x'_{i,q}}{2} \right) \lvert 0 \rangle - i e^{i x'_{i, q}/2} \sin \left (\frac{x'_{i, q}}{2} \right) \lvert 1 \rangle.
\end{equation}

The example constructs these product states directly as dense complex vectors instead of inserting the feature-dependent rotations into the trainable circuit. This separates classical input data from trainable circuit parameters and prevents the encoded feature angles from being registered as optimizer variables.

A mini-batch containing $B$ records is assembled as a contiguous \code{Tensor} of shape $[B, 2^{10}]$. It is then passed to a \code{BatchStateVectorSimulator}. Every row contains one independently normalized input state, while all rows share the same variational circuit and readout observable.

\subsubsection{Variational Classifier and Quantum Readout}

\begin{figure}[!htbp]
    \centering
    \includegraphics[width=0.7\textwidth]{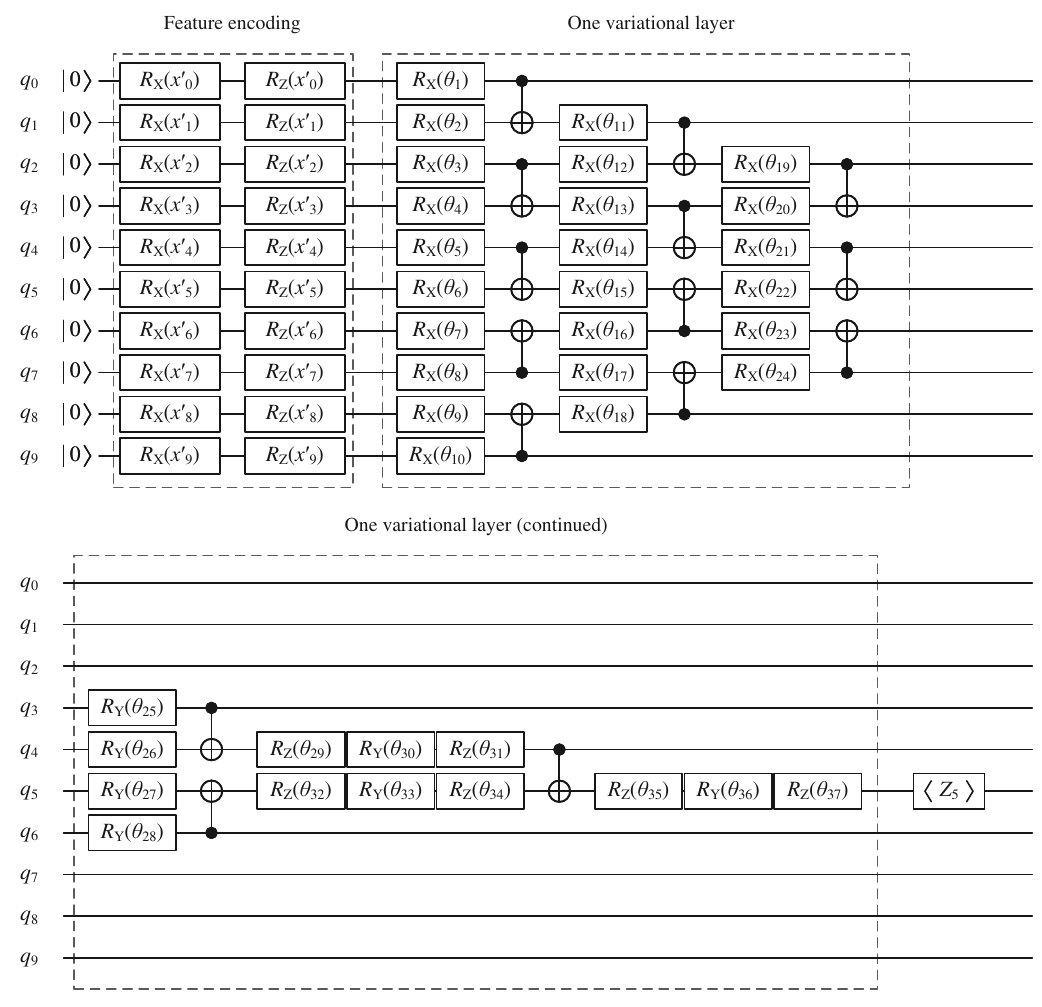}
    \caption{Ten-qubit QNN circuit for classification. Each feature $x'_q$ is encoded by an $R_X$ rotation followed by an $R_Z$ rotation. The dashed block represents one variational layer comprising 37 trainable rotation angles and 15 CNOT gates. The expectation value $\langle Z_5 \rangle$ provides the classification logit.}
    \label{fig:qnn_classifier_circuit}
\end{figure}

As shown in Figure~\ref{fig:qnn_classifier_circuit}, the variational circuit contains one variational layer with 37 rotation parameters and 15 CNOT gates. The layer begins with trainable $R_X$ rotations on all ten qubits and subsequently alternates additional rotations with several stages of entangling gates. Its connectivity progressively transfers information from the outer qubits toward the central part of the circuit. The final stages contain trainable $R_Y$ and $R_Z$ rotations on qubits $q_4$ and $q_5$. All 37 angles are initialized from a standard normal distribution using the same fixed random seed.

The classifier reads out the Pauli-$Z$ expectation value of qubit $q_5$. For sample $i$, the output is: 

\begin{equation}
z_i = \langle \phi (\mathbf{x}'_i) \rvert U^{\dagger} (\boldsymbol{\theta}) Z_5 U (\boldsymbol{\theta}) \lvert \phi (\mathbf{x}'_i) \rangle.
\end{equation}

The batched simulator evaluates the same circuit for all input rows and returns the vector: 

\begin{equation}
\mathbf{z} = [z_1, z_2, \ldots, z_B].
\end{equation}

Each $z_i$ lies in $[-1,1]$ and is used directly as a binary classification logit. Its corresponding positive-class probability is interpreted as: 

\begin{equation}
p_i = \sigma(z_i) = \frac{1}{1 + \exp(-z_i)}.
\end{equation}

A sample is assigned to the positive class when $z_i \geq 0$, which is equivalent to $p_i \geq 0.5$.

\subsubsection{Mini-Batch Training and Evaluation}

The classifier is trained using binary cross entropy with logits. For a mini-batch of size $B$, the loss is

\begin{equation}
\mathcal{L} (\boldsymbol{\theta}) = -\frac{1}{B} \sum_{i=1}^{B} \left[ y_i \log \sigma(z_i) + (1 - y_i) \log \left (1 - \sigma(z_i) \right) \right].
\end{equation}

The expectation vector returned by the batched simulator remains part of the \code{Tensor} computation graph. Consequently, the binary cross-entropy implementation supplies the upstream derivative of each sample loss to the quantum expectation node. The batched adjoint procedure then accumulates the contributions of all rows into the shared circuit parameters.

The released example trains the circuit for five epochs using mini-batches of 100 records and Adam with a learning rate of $0.01$. At the beginning of every epoch, the training indices are shuffled. For each mini-batch, \arcqml{} constructs the encoded batch state, evaluates the 100 logits, forms the mean binary cross-entropy loss, performs backward propagation, updates the circuit parameters, and clears the accumulated gradients.

After each epoch, the validation loss and classification accuracy are evaluated with gradient recording disabled. The final test predictions are similarly evaluated without constructing a reverse-mode graph. The example reports Receiver-Operating-Characteristic Area Under the Curve (ROC-AUC) and Precision-Recall Area Under the Curve (PR-AUC) from the resulting test scores. These metrics are computed from the continuous logits rather than from thresholded class labels.

This application covers batch-state construction, shared-circuit execution, differentiable quantum-to-classical composition, vector-Jacobian products, mini-batch parameter updates, and inference under disabled gradient recording.

\subsection{Common Workflow and Distinct Execution Patterns}

Although the two applications solve different problems, both use the same differentiable programming sequence. A circuit and an observable define the quantum computation, the simulator returns an ordinary \code{Tensor}, classical operations convert that \code{Tensor} into an objective, and a call to backward propagation supplies gradients to the circuit parameters. The optimizer can then update those parameters without a separate quantum-gradient interface. These two examples therefore demonstrate how the same \arcqml{} abstractions support both variational physical simulation and batched quantum machine learning.

\section{Experimental Evaluation and Reproducibility}

This section evaluates \arcqml{} on two representative workloads: VQE and QNN. The VQE experiments examine the performance of single-state variational computation under different numbers of qubits, Hamiltonian sizes, and circuit layer counts. The QNN experiments evaluate end-to-end training efficiency under batched inputs and multicore CPU execution. \arcqml{} is compared with MindQuantum, PennyLane, TensorCircuit, and TensorFlow Quantum.

\subsection{General Experimental Setup}

All experiments were conducted on a Linux server equipped with an Intel Xeon Platinum 8253 processor running at 2.20 GHz. The versions of the software environment and frameworks used in the experiments are listed in Table~\ref{tab:software-environment}.

\begin{table}[!htbp]
\centering
\caption{Software environment and framework versions used in the experiments.}
\label{tab:software-environment}
\small
\begin{tabular}{cc}
\hline
\textbf{Software or framework} & \textbf{Version} \\
\hline
Python                  & 3.11.15 \\
\arcqml{}               & 0.1.0   \\
MindQuantum             & 0.12.0  \\
PennyLane               & 0.45.1  \\
PennyLane-Lightning     & 0.45.0  \\
TensorCircuit           & 0.12.0  \\
TensorFlow Quantum      & 0.7.6   \\
\hline
\end{tabular}
\end{table}

\begin{figure}[!htbp]
    \centering
    \includegraphics[width=0.6\textwidth]{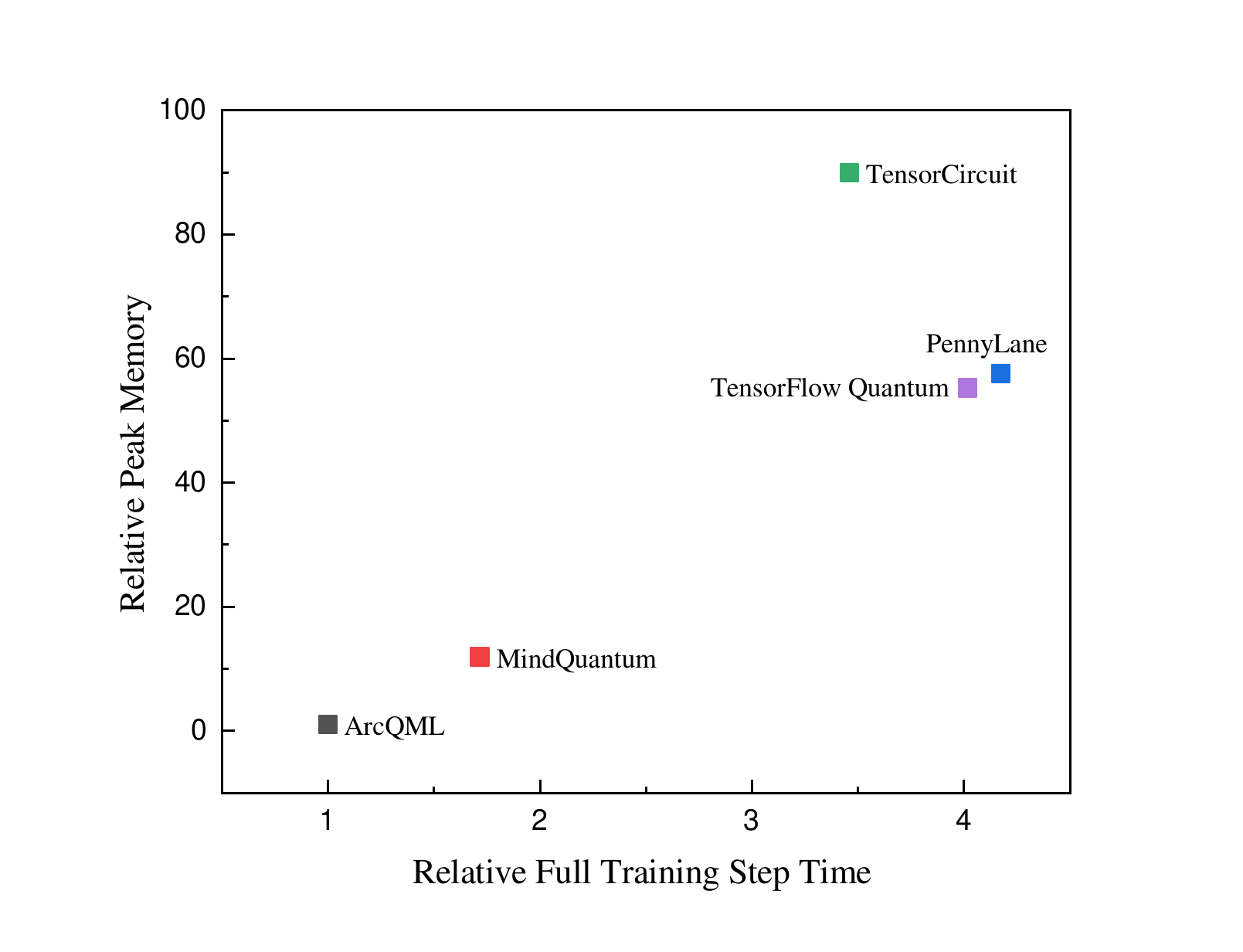}
    \caption{Overall VQE performance across 27 benchmark configurations shared by all five frameworks, covering six molecular systems with 4-14 qubits and circuit layer counts of 6, 17, 34, 67, and 134. Each point represents the geometric means of the per-configuration full training step time and peak memory ratios relative to \arcqml{}, with each ratio calculated as the framework value divided by the corresponding \arcqml{} value. \arcqml{} is normalized to $(1,1)$, and lower values indicate better performance.}
    \label{fig:VQE_overall}
\end{figure}

\begin{figure}[!htbp]
    \centering
    \includegraphics[width=\textwidth]{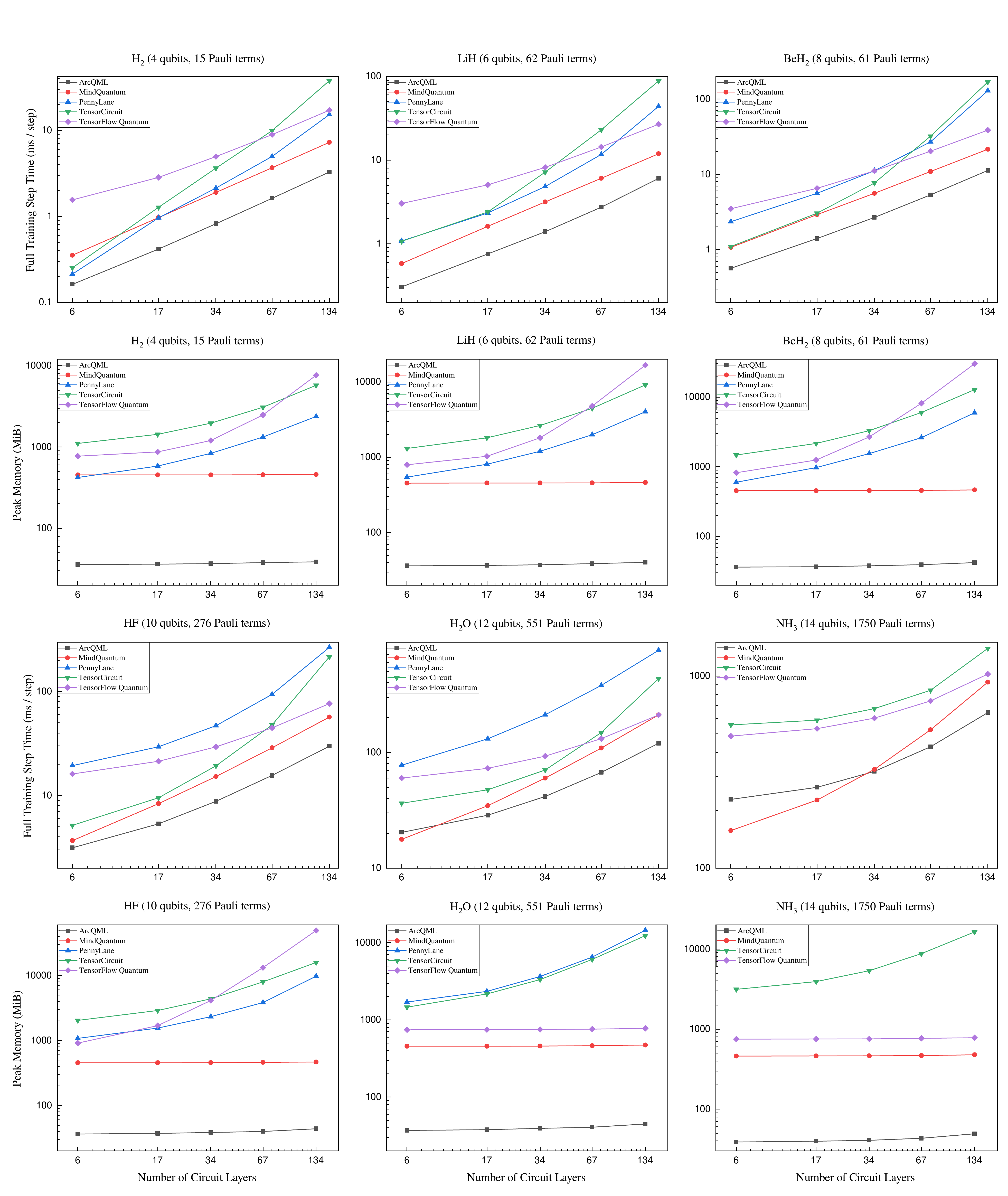}
    \caption{VQE performance across five circuit layer counts (6, 17, 34, 67, and 134) for six molecular systems with 4-14 qubits. The first and third rows show full training step time, while the second and fourth rows show peak memory. The top two rows correspond to $H_2$, $LiH$, and $BeH_2$, and the bottom two rows correspond to $HF$, $H_2O$, and $NH_3$, from left to right.}
    \label{fig:VQE_qubits_all}
\end{figure}

\subsection{VQE Performance}

VQE benchmarks evaluate the molecular Hamiltonians of  $H_2$, $LiH$, $BeH_2$, $HF$, $H_2O$, and $NH_3$. All Hamiltonians are constructed in the STO-3G basis and converted into qubit operators using Jordan-Wigner transformation. In the order listed, the systems contain 4, 6, 8, 10, 12, and 14 qubits, and their Hamiltonians contain 15, 62, 61, 276, 551, and 1750 Pauli terms, respectively. Each molecular system is tested with 6, 17, 34, 67 and 134 circuit layers, giving 30 benchmark configurations. The circuit starts from the Hartree-Fock reference state. Each variational layer applies an $R_Y$ rotation and an $R_Z$ rotation to every qubit, followed by a ring of CNOT gates. All frameworks use the same deterministic initialization rule $\theta_k=0.04\sin[0.37(k+1)]$, with parameter indices starting from zero. Each run performs 100 Adam updates with a learning rate of $0.05$, $\beta_1=0.9$, $\beta_2=0.999$, and $\epsilon=10^{-8}$, where $\beta_1$ and $\beta_2$ are the exponential decay rates for the moving averages of the gradients and squared gradients, respectively, and $\epsilon$ is a small constant added to the denominator for numerical stability. All VQE benchmarks used a single CPU worker restricted to one logical CPU core. For frameworks with multiple execution options, the fastest candidate is selected using five-step preliminary runs. We report full training step time and peak memory. Full training step time includes circuit simulation, energy evaluation, gradient computation, and optimizer parameter updates, while peak memory is defined as the maximum resident memory of the entire benchmark process.

Figure~\ref{fig:VQE_overall} summarizes the overall comparison across the 27 configurations with results available for all five frameworks. \footnote{PennyLane’s just-in-time (JIT) compilation took too long to obtain results for the 14-qubit $NH_3$ circuits with 34, 67, and 134 layers.} For each baseline, full training step time and peak memory are divided by the corresponding \arcqml{} values, and these ratios are summarized using geometric means. \arcqml{} is normalized to $(1,1)$, with lower values indicating better performance. Relative to MindQuantum, PennyLane, TensorCircuit, and TensorFlow Quantum, \arcqml{} achieves average speedups of $1.72\times$, $4.17\times$, $3.46\times$, and $4.02\times$, respectively. Averaged in the same way, these baselines require $11.90\times$, $57.52\times$, $89.92\times$, and $55.26\times$ the peak memory used by \arcqml{}, respectively.

\begin{table}[!htbp]
\centering
\caption{Full training step time and peak memory across all 30 tested VQE configurations. Time is reported in milliseconds per step and memory in MiB. The lowest available time and memory values in each row are independently shown in bold.}
\label{tab:vqe_all_results}
\begin{tabular}{ccccccccccc}
\toprule
\multirow{2}{*}{Circuit Layers} & \multicolumn{2}{c}{\arcqml{}} & \multicolumn{2}{c}{MindQuantum} & \multicolumn{2}{c}{PennyLane} & \multicolumn{2}{c}{TensorCircuit} & \multicolumn{2}{c}{TensorFlow Quantum} \\
\cmidrule(lr){2-3}\cmidrule(lr){4-5}\cmidrule(lr){6-7}\cmidrule(lr){8-9}\cmidrule(lr){10-11}
& Time & Memory & Time & Memory & Time & Memory & Time & Memory & Time & Memory \\
\midrule
\multicolumn{11}{l}{$H_2$ (4 qubits, 15 Pauli terms)} \\
6   & \textbf{0.162} & \textbf{35.9} & 0.353 & 453.6 & 0.213 & 421.7 & 0.252 & 1105.8 & 1.557 & 771.6 \\
17  & \textbf{0.416} & \textbf{36.3} & 0.967 & 453.8 & 0.961 & 583.8 & 1.273 & 1430.0 & 2.840 & 869.5 \\
34  & \textbf{0.819} & \textbf{36.9} & 1.895 & 454.5 & 2.133 & 836.8 & 3.630 & 1961.2 & 4.947 & 1202.8 \\
67  & \textbf{1.620} & \textbf{37.9} & 3.678 & 455.7 & 4.973 & 1325.3 & 9.919 & 3076.4 & 8.908 & 2476.9 \\
134 & \textbf{3.280} & \textbf{38.7} & 7.266 & 458.7 & 15.248 & 2369.4 & 37.865 & 5732.7 & 17.126 & 7612.5 \\
\midrule
\multicolumn{11}{l}{LiH (6 qubits, 62 Pauli terms)} \\
6   & \textbf{0.305} & \textbf{36.1} & 0.581 & 453.7 & 1.082 & 543.8 & 1.069 & 1307.9 & 3.028 & 794.2 \\
17  & \textbf{0.758} & \textbf{36.6} & 1.615 & 454.3 & 2.338 & 805.4 & 2.401 & 1810.7 & 5.068 & 1028.7 \\
34  & \textbf{1.393} & \textbf{37.3} & 3.168 & 455.1 & 4.841 & 1198.3 & 7.181 & 2637.6 & 8.175 & 1808.6 \\
67  & \textbf{2.739} & \textbf{38.7} & 6.055 & 457.2 & 11.697 & 1987.6 & 23.045 & 4467.6 & 14.366 & 4770.1 \\
134 & \textbf{6.039} & \textbf{40.2} & 11.878 & 461.9 & 43.708 & 4016.3 & 88.114 & 9118.3 & 26.831 & 16680.5 \\
\midrule
\multicolumn{11}{l}{$BeH_2$ (8 qubits, 61 Pauli terms)} \\
6   & \textbf{0.566} & \textbf{36.3} & 1.073 & 453.8 & 2.350 & 599.9 & 1.101 & 1476.8 & 3.496 & 822.6 \\
17  & \textbf{1.405} & \textbf{36.9} & 2.917 & 454.5 & 5.591 & 972.9 & 3.053 & 2164.8 & 6.522 & 1249.7 \\
34  & \textbf{2.676} & \textbf{37.9} & 5.597 & 455.8 & 11.175 & 1546.5 & 7.679 & 3313.1 & 11.117 & 2685.2 \\
67  & \textbf{5.350} & \textbf{39.5} & 10.910 & 458.9 & 27.059 & 2620.9 & 32.166 & 6025.8 & 20.294 & 8167.3 \\
134 & \textbf{11.252} & \textbf{42.3} & 21.543 & 465.4 & 128.688 & 5976.9 & 168.046 & 12819.3 & 38.592 & 30177.5 \\
\midrule
\multicolumn{11}{l}{HF (10 qubits, 276 Pauli terms)} \\
6   & \textbf{3.135} & \textbf{36.4} & 3.677 & 454.3 & 19.375 & 1079.0 & 5.162 & 2039.1 & 16.132 & 915.3 \\
17  & \textbf{5.334} & \textbf{37.2} & 8.351 & 455.3 & 29.503 & 1556.2 & 9.531 & 2902.1 & 21.381 & 1693.1 \\
34  & \textbf{8.793} & \textbf{38.5} & 15.234 & 456.9 & 47.055 & 2335.7 & 19.290 & 4377.6 & 29.369 & 4144.4 \\
67  & \textbf{15.632} & \textbf{39.9} & 28.798 & 460.9 & 94.198 & 3839.9 & 47.770 & 7990.2 & 44.763 & 13234.8 \\
134 & \textbf{29.852} & \textbf{43.9} & 56.827 & 468.7 & 266.846 & 9785.7 & 216.058 & 15882.9 & 76.771 & 49243.2 \\
\midrule
\multicolumn{11}{l}{$H_2O$ (12 qubits, 551 Pauli terms)} \\
6   & 20.335 & \textbf{36.9} & \textbf{17.734} & 455.4 & 77.466 & 1706.4 & 36.337 & 1463.2 & 60.003 & 745.1 \\
17  & \textbf{28.679} & \textbf{37.8} & 34.640 & 456.2 & 131.247 & 2347.3 & 47.579 & 2167.6 & 72.957 & 747.7 \\
34  & \textbf{41.618} & \textbf{39.2} & 59.973 & 458.4 & 211.911 & 3659.4 & 70.453 & 3329.5 & 93.063 & 751.8 \\
67  & \textbf{67.140} & \textbf{40.7} & 109.308 & 463.2 & 380.198 & 6526.2 & 148.791 & 6078.2 & 131.682 & 760.9 \\
134 & \textbf{119.889} & \textbf{44.8} & 211.211 & 472.5 & 763.646 & 14505.6 & 435.263 & 12349.2 & 211.026 & 777.1 \\
\midrule
\multicolumn{11}{l}{$NH_3$ (14 qubits, 1750 Pauli terms)} \\
6   & 227.634 & \textbf{38.8} & \textbf{156.669} & 460.4 & 410.017 & 16298.1 & 555.622 & 3137.5 & 486.612 & 750.5 \\
17  & 263.348 & \textbf{39.7} & \textbf{226.173} & 461.8 & 493.837 & 16477.4 & 588.712 & 3914.4 & 532.006 & 752.8 \\
34  & \textbf{318.394} & \textbf{40.8} & 326.376 & 463.2 & -- & -- & 676.153 & 5366.6 & 603.005 & 756.1 \\
67  & \textbf{428.024} & \textbf{43.3} & 524.251 & 467.3 & -- & -- & 842.077 & 8770.9 & 741.304 & 766.2 \\
134 & \textbf{644.410} & \textbf{49.2} & 927.838 & 478.2 & -- & -- & 1392.102 & 16386.1 & 1022.979 & 780.3 \\
\bottomrule
\end{tabular}
\end{table}

Figure~\ref{fig:VQE_qubits_all} and Table~\ref{tab:vqe_all_results} present the full training step time across 30 configurations. Increasing the circuit layer counts from 6 to 134 raises \arcqml{}'s full training step time by factors of $2.83$--$20.19$. Among the available results, \arcqml{} achieves the shortest full training step time, except for the six-layer $H_2O$ circuit and the $NH_3$ circuits with 6 and 17 layers, for which MindQuantum is faster. At 134 layers, \arcqml{} is the fastest framework for all six molecular systems, achieving speedups of $1.44$--$14.94\times$ over the available framework results. These measurements demonstrate \arcqml{}'s full training step time advantage across most tested configurations.

Peak memory results in Figure~\ref{fig:VQE_qubits_all} and Table~\ref{tab:vqe_all_results} show that \arcqml{} has the lowest peak memory in all 30 configurations, with values ranging from 35.9 to 49.2 MiB. Increasing the circuit layer count from 6 to 134 increases its peak memory by only $7.85$--$26.58\%$ across the six molecular systems, although the number of trainable parameters increases to $22.33\times$ its original value. Even the most memory-efficient available framework in each configuration requires $9.73$--$12.57\times$ the memory used by \arcqml{}, corresponding to a reduction of $89.72$--$92.04\%$. These results demonstrate a consistent peak memory advantage, together with modest memory growth as the circuits become larger.

For six-layer VQE circuits, the energies obtained after 100 training steps show close numerical agreement across implementations. Across the six molecular systems, the maximum absolute difference between the energies obtained by \arcqml{} and MindQuantum is $1.14 \times 10^{-7}$ Hartree, while the corresponding maximum difference between \arcqml{} and PennyLane is $5.02 \times 10^{-8}$ Hartree.

\subsection{QNN Performance}

QNN benchmarks use 1000 records from the German Credit dataset with ten selected input features, divided into 800 training, 100 validation, and 100 test samples. All configurations use ten qubits and the same feature encoding method. Each feature is encoded on its corresponding qubit by an $R_X$ rotation followed by an $R_Z$ rotation. The expectation value of the single Pauli observable $Z_5$ serves as the classification logit, with ground-truth labels derived from the dataset's \texttt{Creditability} label. Circuit layer counts of 1, 10, 20, 30, and 40 are evaluated, each with 4, 8, 16, 32, and 64 CPU workers, yielding 25 configurations per framework. All frameworks use the same preprocessed data splits and binary cross-entropy loss with logits. Training runs for 20 epochs with a batch size of 100. Adam uses a learning rate of $0.01$, $\beta_1=0.9$, $\beta_2=0.999$, and $\epsilon=10^{-8}$. Full training time defined as the wall-clock duration of the training loop including forward and backward passes, Adam updates, periodic validation, checkpoint saving, and restoration of the selected checkpoint, and full validation time defined as the wall-clock duration of a separate post-training evaluation of validation samples are reported.

\begin{figure}[!htbp]
    \centering
    \includegraphics[width=0.6\textwidth]{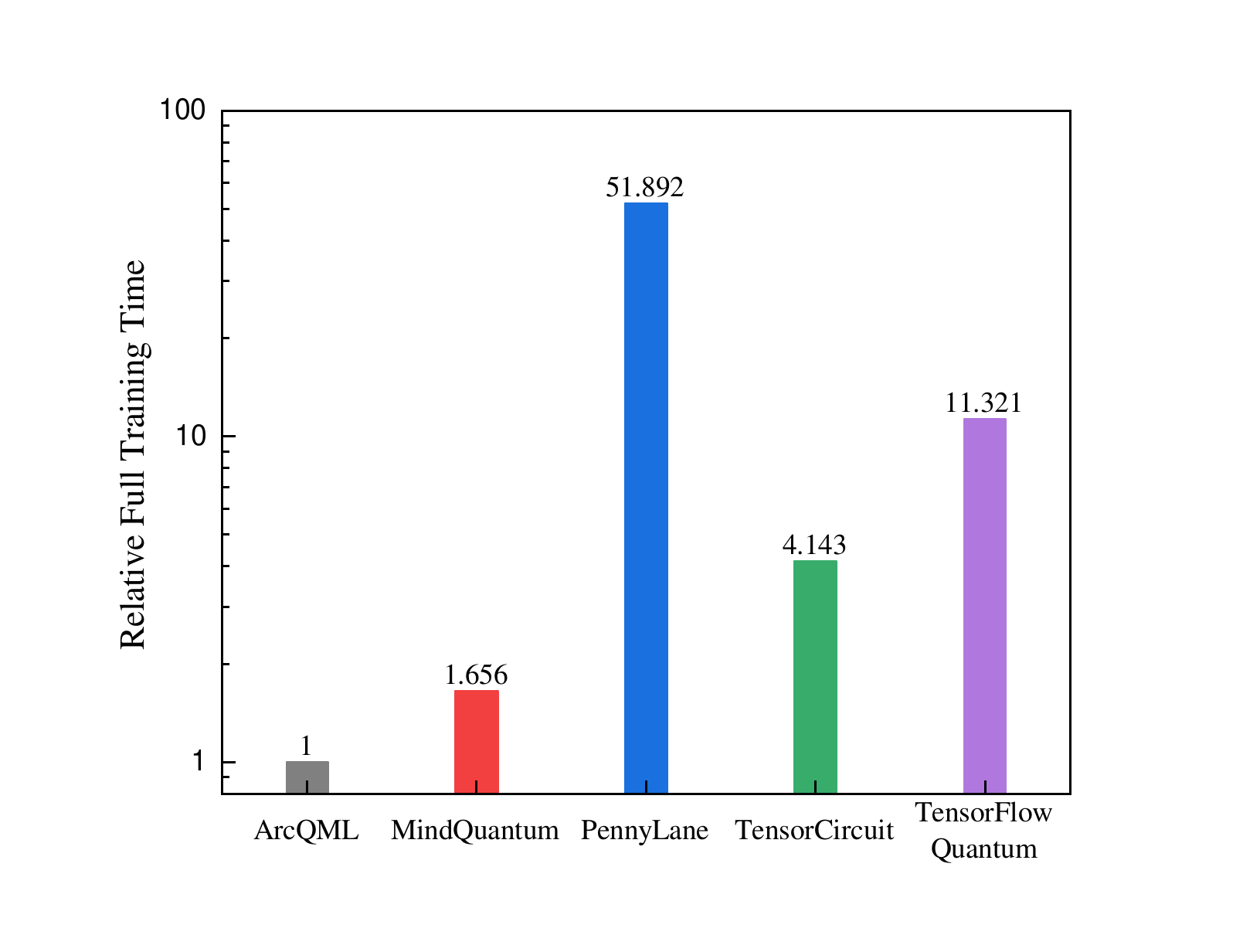}
    \caption{Overall QNN full training time relative to ArcQML across the tested circuit layer counts and CPU worker settings. ArcQML is set to 1, and each bar shows the corresponding training-time multiplier for that framework. Lower values indicate shorter training time.}
    \label{fig:QNN_overall}
\end{figure}

\begin{figure}[!htbp]
    \centering
    \includegraphics[width=\textwidth]{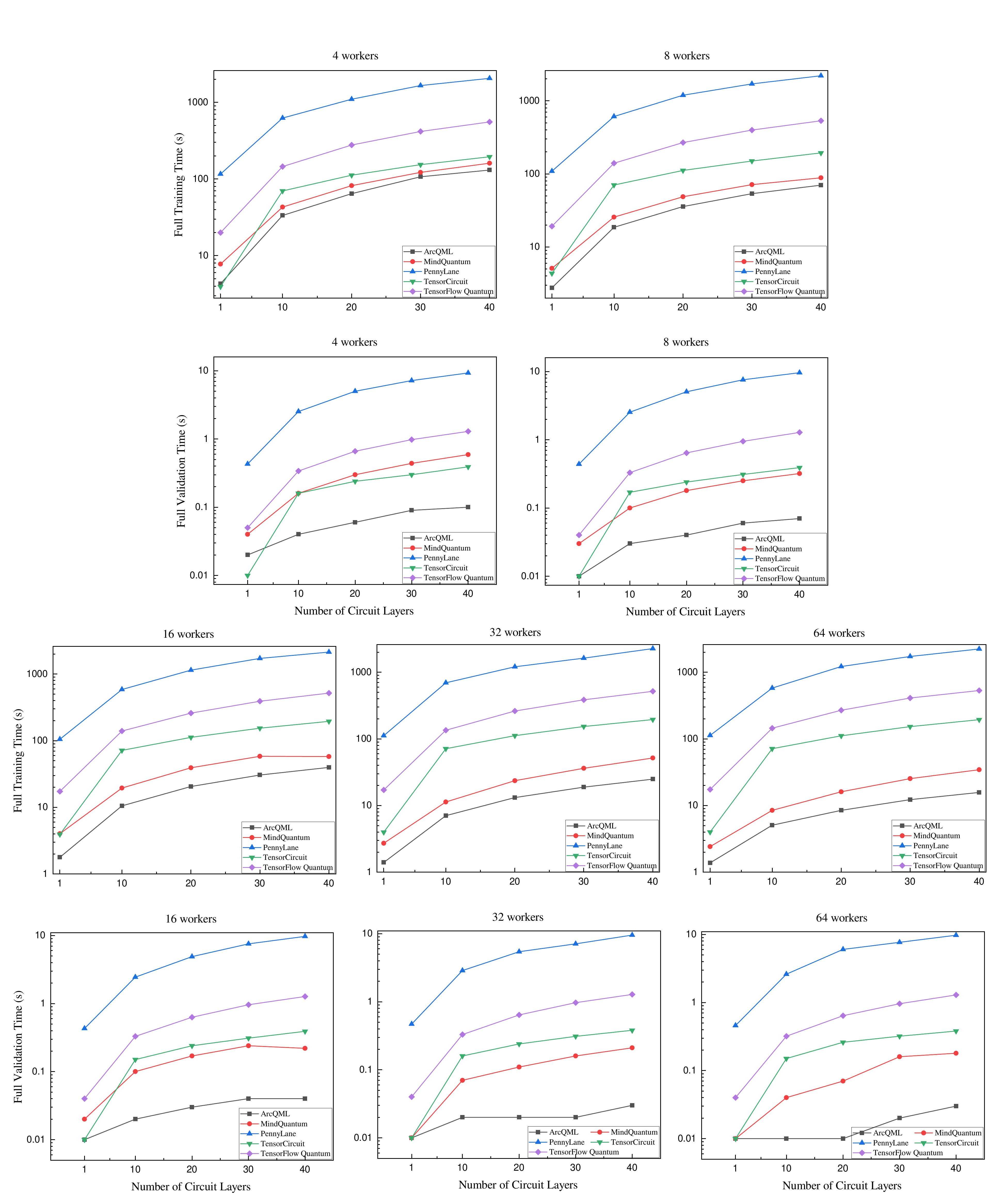} 
    \caption{Full training time and full validation time of ten-qubit QNN across 25 configurations with 1, 10, 20, 30, and 40 variational layers and 4, 8, 16, 32, and 64 CPU workers. The top two rows correspond to 4 and 8 workers, while the bottom two rows correspond to 16, 32, and 64 workers, from left to right. The first and third rows show full training time, and the second and fourth rows show full validation time. Times are reported in seconds on logarithmic scales.}
    \label{fig:QNN_qubits_all}
\end{figure}

Figure~\ref{fig:QNN_overall} presents the full training time ratios of the four baselines relative to \arcqml{}, representing \arcqml{}'s average training speedups across the 25 configurations shared by all frameworks. Each baseline's full training time is divided by the corresponding \arcqml{} value at the same circuit layer count and CPU worker setting, and the resulting ratios are summarized using geometric means. With \arcqml{} normalized to 1, the baseline values are $1.66$, $51.89$, $4.14$, and $11.32$ for MindQuantum, PennyLane, TensorCircuit, and TensorFlow Quantum, respectively, with lower values indicating better performance.

\begin{table}[!htbp]
\centering
\caption{Full training time and full validation time of the ten-qubit QNN across all 25 tested configurations, in seconds. The lowest reported training and validation times in each row are independently shown in bold.}
\label{tab:qnn_all_times}
\begin{tabular}{ccccccccccc}
\toprule
\multirow{2}{*}{Circuit Layers} & \multicolumn{2}{c}{\arcqml{}} & \multicolumn{2}{c}{MindQuantum} & \multicolumn{2}{c}{PennyLane} & \multicolumn{2}{c}{TensorCircuit} & \multicolumn{2}{c}{TensorFlow Quantum} \\
\cmidrule(lr){2-3}\cmidrule(lr){4-5}\cmidrule(lr){6-7}\cmidrule(lr){8-9}\cmidrule(lr){10-11}
& Training & Validation & Training & Validation & Training & Validation & Training & Validation & Training & Validation \\
\midrule
\multicolumn{11}{l}{4 CPU workers} \\
1  & 4.31 & 0.02 & 7.77 & 0.04 & 115.77 & 0.43 & \textbf{3.94} & \textbf{0.01} & 19.96 & 0.05 \\
10 & \textbf{33.40} & \textbf{0.04} & 43.02 & 0.16 & 623.28 & 2.53 & 69.88 & 0.16 & 145.09 & 0.34 \\
20 & \textbf{64.39} & \textbf{0.06} & 81.76 & 0.30 & 1094.38 & 5.00 & 112.11 & 0.24 & 277.12 & 0.66 \\
30 & \textbf{106.66} & \textbf{0.09} & 121.93 & 0.44 & 1649.31 & 7.19 & 153.86 & 0.30 & 416.43 & 0.98 \\
40 & \textbf{130.42} & \textbf{0.10} & 160.52 & 0.59 & 2054.75 & 9.28 & 194.68 & 0.39 & 554.18 & 1.29 \\
\midrule
\multicolumn{11}{l}{8 CPU workers} \\
1  & \textbf{2.76} & \textbf{0.01} & 5.10 & 0.03 & 108.79 & 0.44 & 4.34 & \textbf{0.01} & 19.18 & 0.04 \\
10 & \textbf{18.53} & \textbf{0.03} & 25.58 & 0.10 & 608.31 & 2.54 & 70.34 & 0.17 & 139.91 & 0.33 \\
20 & \textbf{35.75} & \textbf{0.04} & 48.55 & 0.18 & 1188.99 & 5.05 & 111.35 & 0.24 & 267.69 & 0.64 \\
30 & \textbf{53.68} & \textbf{0.06} & 71.14 & 0.25 & 1701.42 & 7.57 & 149.77 & 0.31 & 397.10 & 0.95 \\
40 & \textbf{70.11} & \textbf{0.07} & 88.27 & 0.32 & 2200.12 & 9.60 & 193.80 & 0.39 & 531.94 & 1.28 \\
\midrule
\multicolumn{11}{l}{16 CPU workers} \\
1  & \textbf{1.78} & \textbf{0.01} & 4.02 & 0.02 & 105.04 & 0.43 & 3.93 & \textbf{0.01} & 17.30 & 0.04 \\
10 & \textbf{10.51} & \textbf{0.02} & 19.47 & 0.10 & 586.24 & 2.44 & 71.46 & 0.15 & 139.65 & 0.33 \\
20 & \textbf{20.50} & \textbf{0.03} & 39.18 & 0.17 & 1146.40 & 4.88 & 112.29 & 0.24 & 258.93 & 0.63 \\
30 & \textbf{30.56} & \textbf{0.04} & 58.37 & 0.24 & 1719.28 & 7.54 & 153.90 & 0.31 & 391.51 & 0.96 \\
40 & \textbf{39.74} & \textbf{0.04} & 57.81 & 0.22 & 2133.29 & 9.71 & 195.28 & 0.39 & 517.23 & 1.27 \\
\midrule
\multicolumn{11}{l}{32 CPU workers} \\
1  & \textbf{1.40} & \textbf{0.01} & 2.72 & \textbf{0.01} & 111.98 & 0.47 & 3.99 & \textbf{0.01} & 17.11 & 0.04 \\
10 & \textbf{7.06} & \textbf{0.02} & 11.30 & 0.07 & 694.77 & 2.87 & 71.32 & 0.16 & 134.87 & 0.33 \\
20 & \textbf{13.14} & \textbf{0.02} & 23.55 & 0.11 & 1210.03 & 5.42 & 111.50 & 0.24 & 261.26 & 0.64 \\
30 & \textbf{18.88} & \textbf{0.02} & 36.12 & 0.16 & 1626.51 & 7.08 & 153.60 & 0.31 & 385.87 & 0.97 \\
40 & \textbf{24.83} & \textbf{0.03} & 51.64 & 0.21 & 2260.25 & 9.52 & 195.21 & 0.38 & 517.50 & 1.28 \\
\midrule
\multicolumn{11}{l}{64 CPU workers} \\
1  & \textbf{1.38} & \textbf{0.01} & 2.42 & \textbf{0.01} & 112.72 & 0.46 & 4.00 & \textbf{0.01} & 17.42 & 0.04 \\
10 & \textbf{5.07} & \textbf{0.01} & 8.47 & 0.04 & 579.20 & 2.61 & 71.35 & 0.15 & 144.94 & 0.32 \\
20 & \textbf{8.46} & \textbf{0.01} & 16.10 & 0.07 & 1218.74 & 6.03 & 111.32 & 0.26 & 268.43 & 0.64 \\
30 & \textbf{12.26} & \textbf{0.02} & 25.34 & 0.16 & 1724.45 & 7.67 & 152.77 & 0.32 & 411.38 & 0.96 \\
40 & \textbf{15.69} & \textbf{0.03} & 34.38 & 0.18 & 2229.39 & 9.75 & 194.55 & 0.38 & 532.76 & 1.29 \\
\bottomrule
\end{tabular}
\end{table}

Figure~\ref{fig:QNN_qubits_all} and Table~\ref{tab:qnn_all_times} jointly show that \arcqml{} achieves the shortest full training time in 24 of the 25 tested configurations. At matched circuit layer counts and CPU worker settings, its training speedups range from $1.14$ to $2.26\times$ over MindQuantum, from $15.46$ to $144.06\times$ over PennyLane, and from $3.90$ to $33.96\times$ over TensorFlow Quantum. Compared with TensorCircuit, \arcqml{} achieves speedups of $1.44$--$14.07\times$ in 24 configurations; the only exception is the one-layer, four-worker configuration, where TensorCircuit is $1.09\times$ faster. Increasing the circuit layer count from 6 to 134 raises \arcqml{}'s full training step time to $2.83$--$20.19\times$ its original value. Meanwhile, \arcqml{}'s full validation time ranges from 0.01 to 0.10 seconds, achieving the lowest or jointly lowest value in 24 configurations. These results demonstrate \arcqml{}'s performance advantages in both training and validation tasks.

Across the tested circuit layer counts, the maximum ROC-AUC difference between \arcqml{} and the other frameworks was 0.0053, while the maximum PR-AUC difference was 0.0057. The reduction in training time therefore did not result in a substantial degradation of model quality.

\section{Limitations and Future Directions}

\arcqml{} currently focuses on CPU-based, dense pure-state simulation of noiseless variational quantum algorithms. Its memory requirement therefore grows exponentially with the number of qubits, limiting the accessible system size and batch size. The current differentiable execution model assumes unitary evolution and exact expectation values of Pauli-sum observables; functions like noise channels, density-matrix simulation, mid-circuit measurement, and quantum-hardware execution are not yet supported. In addition, parameterized gates currently reference scalar circuit parameters directly and cannot contain general symbolic parameter expressions.

Future development will focus on extending both execution capability and performance while preserving \arcqml{}'s unified differentiable programming model. Major directions include GPU acceleration, alternative state representations, noisy and sampled simulation, and integration with quantum hardware backends. Parameter-expression support and additional gradient methods, such as parameter-shift rules, will enable more expressive circuits and execution on non-state vector backends. Reusable circuit execution plans, more efficient Pauli-term evaluation, and improved parallel kernels will reduce training overhead, while broader Python API coverage and more complete checkpoint support will improve usability for practical quantum machine learning workflows.

\section{Conclusion}

This paper presented \arcqml{}, a Rust-native quantum machine learning framework that integrates quantum circuit construction, CPU state vector simulation, automatic differentiation, and classical optimization. Quantum expectation values are represented as differentiable \code{Tensor} objects, enabling gradients to propagate from classical loss functions to shared circuit parameters through an adjoint-state method. \arcqml{} supports both single-state and batched-state execution and provides a unified workflow for variational algorithms such as VQE and QNN.

Experiments on the selected VQE and QNN tasks demonstrate that \arcqml{} provides competitive execution performance while maintaining numerical consistency with existing frameworks. In particular, it achieves low memory consumption in the evaluated VQE workloads and efficient multicore execution for batched QNN. Future work will extend \arcqml{} beyond its current CPU-based pure-state backend through improved observable evaluation, accelerator support, noisy simulation, broader Python API coverage, and integration with quantum hardware.

\phantomsection
\addcontentsline{toc}{section}{Acknowledgments}
\section*{Acknowledgments}

This work is partially supported by the Young Scientists Fund of the Natural Science Foundation of Jiangsu Province (BK20240536) and the National Natural Science Foundation of China (62502203).

\bibliographystyle{IEEEtran}
\bibliography{reference}

\end{document}